\documentclass[10pt]{article}
\usepackage[a4paper, total={6.5in, 8in}]{geometry}

\usepackage[T1]{fontenc}
\usepackage{lmodern}
\usepackage{amsmath,amsthm,amscd,amssymb,latexsym,esint,upref,stmaryrd,enumerate,xcolor,verbatim,yfonts,multicol}
\usepackage{fancyhdr}
\usepackage{graphicx}
\usepackage{pifont}
\usepackage{dcolumn}
\usepackage{bm}
\usepackage{caption,subcaption}

\usepackage{amsthm}
\usepackage{latexsym}
\usepackage{graphics}
\usepackage{amssymb}
\usepackage{amsfonts}
\usepackage{mathrsfs}
\usepackage{bm}
\usepackage{amsmath}
\usepackage{color}
\usepackage[dvipsnames]{xcolor}
\usepackage{arydshln} 
\usepackage[title]{appendix}
\usepackage{float}
\usepackage{authblk}

\usepackage{cancel}

\RequirePackage{graphicx}
\RequirePackage{flushend}
\RequirePackage[colorlinks,citecolor=blue,urlcolor=blue,linkcolor=blue]{hyperref}
\usepackage{wasysym}

\usepackage{mathtools}  

\newtheorem{theorem}{Theorem}[section]

\newtheorem{lemma}[theorem]{Lemma}

\newtheorem{definition}[theorem]{Definition}
\newtheorem{hypothesis}[theorem]{Hypothesis}
\theoremstyle{remark}
\newtheorem{remark}[theorem]{Remark}

\newcommand{\R}{{\mathbb R}}
\newcommand{\N}{{\mathbb N}}

\newcommand{\dott}{\,\cdot\,}

\renewcommand{\a}{\alpha}
\renewcommand{\b}{\beta}

\begin{document}

\title{On perturbing a Sturm--Liouville operator with a $\delta$ and $\delta'$ interaction}

\bigskip

\author[1]{Guglielmo Fucci\footnote{e-mail: fuccig@ecu.edu}}
\affil[1]{\small{Department of Mathematics, East Carolina University}\\ \small{Greenville, North Carolina 27858, USA.}}

\author[2]{Bart Rosenzweig\footnote{e-mail: rosenzweig.26@osu.edu}}
\affil[2]{Department of Mathematics, The Ohio State University, Columbus, OH 43210, USA}

\author[3]{Jonathan Stanfill}
\affil[3]{Division of Geodetic
Science, School of Earth Science, The Ohio State University, Columbus, OH 43210, USA}

\bigskip
\bigskip

\maketitle

\begin{abstract}
General point potentials supported at a given finite point are defined in terms of self-adjoint matching conditions on the solutions of the underlying operator across that point. In the Schr\"{o}dinger setting, point interactions described formally in terms of $\delta$ and $\delta'$ distributions correspond to specific self-adjoint extensions of the second derivative operator. The purpose of this work is to relate these two descriptions and to discuss the interpretation of the classic $\delta$ and $\delta'$ interactions within the framework of Sturm--Liouville theory. We extend Kurasov’s distributional approach to $\delta$ and $\delta'$ point interactions from Schrödinger to general Sturm–Liouville operators. In this setting, we establish the conditions under which distributional perturbations admit a self-adjoint realization and formulate an operator-theoretic definition of point interactions beyond the applicability of the distributional approach. 
\end{abstract}
\section{Introduction}

In one dimension, a second derivative operator endowed with a point interaction, say at the origin, in the distributional formulation, coincides with a given self-adjoint extension of the second derivative operator acting on functions in $W_{2}^{2}(\mathbb{R}\backslash\{0\})$. In particular, Kurasov proved \cite[Thm. 1]{kurasov1996distribution} that by utilizing the distribution theory for discontinuous test functions, the second-order differential operator with the point interaction at the origin   
\begin{equation}\label{0}
L_{X}=-\frac{d^2}{dx^2}(1+x_4 \delta)+i\frac{d}{dx}(2x_3 \delta-ix_4 \delta')+x_1 \delta+(x_2-ix_3)\delta',
\end{equation} 
with  $X=(x_1,x_2,x_3,x_4)\in\mathbb{R}^{4}$, coincides with the second derivative operator defined on domain functions $\phi$ in $W_{2}^{2}(\mathbb{R}\backslash\{0\})$ satisfying the following coupled boundary conditions 
\begin{equation}\label{1}
\left(\begin{array}{c}
	 \phi(0_{+}) \\
	\phi'(0_{+})\\
	\end{array}\right)=\frac{1}{(2-ix_3)^2+x_1x_4-x_2^2}\begin{pmatrix}
(2+x_2)^2-x_1x_4+x_3^2 & -4x_4 \\
4x_1 & (2-x_2)^2-x_1x_4+x_3^2
\end{pmatrix} 
\left(\begin{array}{c}
	 \phi(0_{-}) \\
	\phi'(0_{-})\\
	\end{array}\right),
\end{equation} 
where the expression in the denominator is different than zero. Other point interactions represented by separated boundary conditions are provided in \cite[Thm. 1]{kurasov1996distribution}.  
Relation \eqref{1} allows us to describe the distributional point potentials in terms of the boundary conditions imposed on functions in $W_{2}^{2}(\mathbb{R}\backslash\{0\})$. By setting $x_2=x_3=x_4=0$ in (\ref{1}) one obtains the boundary conditions corresponding to the $\delta$-potential \cite{ADK98}. By setting $x_3=x_4=0$, instead, one obtains the more general $\delta$-$\delta'$ potential \cite{ADK98}. 

The interpretation of the $\delta'$-potential, however, is slightly more involved. According to \cite{albeverio,gesztesy87}, the $\delta'$-potential is described by the boundary conditions
(\ref{1}) with $x_1=x_2=x_3=0$. This coincides with the idea that the boundary conditions appropriate for defining the $\delta'$-potential are the same as the ones that describe the $\delta$-potential but with the function replaced by its derivative 
(that is, $f'(0_{-})=f'(0_{+})=f'(0)$ and $f(0_{+})-f(0_{-})=-x_4 f'(0)$). However, in \cite{SE}, it was shown that the boundary conditions (\ref{1}) with $x_1=x_2=x_3=0$ do not lead to a Schr\"{o}dinger operator perturbed by a derivative of a $\delta$-potential, but rather to a singular density \cite{ADK98}. Therefore, the appropriate boundary conditions that describe the $\delta'$-potential are the ones in (\ref{1}) with $x_1=x_3=x_4=0$. A well-written characterization of the correspondence between boundary conditions and point potentials can be found in Section 4 of \cite{ADK98}. The discrepancy between the two characterizations of the $\delta'$-potential illustrates the two complementary approaches used to describe point potentials. In this work, we will take the second of the two points of view, and whenever we refer to a $\delta'$ potential, unless explicitly stated otherwise, we do not refer to a potential corresponding to the boundary conditions discussed in \cite{albeverio, gesztesy87}.

One approach to defining point potentials, which we could identify as more {\it physical}, starts with a general potential constructed from the  
$\delta$ and $\delta'$ potentials, interpreted as distributions, and then uses the theory of self-adjoint extensions to identify particular point potentials by fixing the extension parameters as in \cite{ADK98,kurasov1996distribution}. The other, more prevalent in \cite{albeverio}, regards the self-adjoint extensions as the fundamental object and defines the point potential, including the $\delta$ and $\delta'$ potentials, as the particular realization of a self-adjoint extension of the second derivative operator.  

We can summarize the above discussion by emphasizing that, as shown in \cite{kurasov1996distribution}, for Schr\"{o}dinger operators the distributional formulation of the $\delta$ and $\delta'$ potentials can be directly related to self-adjoint extensions of a second derivative operator acting on functions in $W_{2}^{2}(\mathbb{R}\backslash\{0\})$. In particular, the jump conditions suitable for the $\delta$ and $\delta'$ distributions correspond to $SL(2,\R)$ matrices $M_\delta$ and $M_{\delta'}$ associated with specific self-adjoint extensions, that is
\begin{align}
    M_{\delta}=\begin{pmatrix}
        1&0 \\
        x_1&1
    \end{pmatrix},\quad x_1\in\R,\quad M_{\delta'} =\begin{pmatrix}
        \frac{2+x_2}{2-x_2}&0 \\
        0&\frac{2-x_2}{2+x_2}
    \end{pmatrix},\quad x_2\in\R/\{-2,2\}.
\end{align}

Since a direct correspondence exists between the distributional description of the $\delta$ and $\delta'$ potentials and their description in terms of $SL(2,\R)$ matrices characterizing self-adjoint extensions, it is natural to ask whether an analogous correspondence holds for Sturm--Liouville operators.
In other words, we ask the question: 
\vspace{1pt}
\begin{center}
   {\it How should one interpret a Sturm--Liouville operator perturbed by a $\delta$ and/or $\delta'$ potential?} 
\end{center}
\vspace{1pt}
The question above has been approached from several different perspectives in the Sturm--Liouville literature. In \cite{Sav03}, the authors developed a regularization of the Schr\"{o}dinger expression for distributional potentials $q$ by means of Shin-Zettl quasi-derivatives. This approach was then extended to general Sturm--Liouville expressions on a finite interval in \cite{Gori10} where the authors considered a distributional potential but not explicitly point potentials. More general Sturm--Liouville expressions admitting distributional potential coefficients have also been studied in \cite{eckh13}. In this work, the authors analyze Sturm--Liouville operators, their self-adjoint extensions and boundary conditions, resolvents, and Weyl–Titchmarsh–Kodaira
theory for measure-valued coefficients. They include in particular the study of local and non-local $\delta$ and $\delta'$ potentials; in their approach, point masses in the measure coefficients generate a jump in the quasi-derivative in the case of the $\delta$-potential  and a jump in the function in the case of the $\delta'$-potential (i.e. the $\delta'$-potential is interpreted in the sense of \cite{albeverio,gesztesy87}). In \cite{wang15}, Wang and Zettl analyzed the problem from a different viewpoint, treating discontinuity conditions at an interior point as the primary objects defining self-adjoint Sturm-–Liouville realizations. In particular, they noted that such conditions are referred to as point interactions in the physics literature and showed how they can be incorporated into self-adjoint Sturm--Liouville problems within a two-interval framework (this idea was generalized in \cite{FS26} to $N$ interior points). Lastly, the spectral theory of Sturm--Liouville operators with $\delta$-potentials centered at a discrete set of points $x_k$ on the positive real axis was developed in \cite{Y14}, which extends to the Sturm--Liouville case of the analysis performed in the Schr\"{o}dinger setting in \cite{AKM10}.    

The approach adopted in the present paper is different from those outlined above. Rather than introducing the point interaction {\it a priori} through either measure coefficients or prescribed transmission conditions, we begin with the formal perturbation of the standard Sturm--Liouville potential term by distributions supported at an interior point $x_0$ on an interval which may or may not be finite. By extending the distributional approach of Kurasov from the Schr\"{o}dinger setting to the general Sturm--Liouville differential expression, we are able to derive matching conditions at $x_0$ associated with the corresponding point interactions. These matching conditions, in turn, determine particular self-adjoint restrictions of the maximal Sturm--Liouville operator, which we use to define, in particular, the $\delta$ and $\delta'$ point potentials; see Definition \ref{def2.14}.  In this way, under suitable assumptions on the leading coefficient of the Sturm--Liouville expression, we establish a direct correspondence between the distributional description of the point potentials and their realization through self-adjoint Sturm--Liouville operators. 

The outline of the paper is as follows. In the next section we provide the main ideas of Kurasov's theory of distributions for discontinuous test functions with particular emphasis on the results that are necessary in the Sturm--Liouville setting. We extend Kurasov's approach to Sturm--Liouville expressions perturbed by the distributional $\delta$ and $\delta'$ potentials. From there we derive matching conditions at $x_0$ which determine the self-adjoint restrictions of the maximal operator corresponding to the point potentials. The section concludes with an explicit definition of $\delta$ and $\delta'$ potentials in the Sturm--Liouville setting. Section \ref{Sec3} introduces a $\delta^{[1]}$-interaction in Definition \ref{def3.4} based on the quasi-derivative, and discusses its relation to the $\delta'$-potential. $\beta$-type matching conditions are also introduced. Section \ref{sec4} provides an independent derivation of the matching conditions associated with the $\delta$ and $\delta'$ potentials by by employing localized integration methods (see \cite{G93}). The last section offers an analysis of the changes to the spectrum of the Jacobi differential operator under a $\delta$-$\delta'$ perturbation located at the origin.       

\section{The \texorpdfstring{$\delta_{x_0}$}{delta} and \texorpdfstring{$\delta'_{x_0}$}{delta'} point interactions}\label{Sec2}

To address the question posed in the Introduction, we need to utilize the mathematical framework of distribution theory for discontinuous test
functions developed by Kurasov in \cite{kurasov1996distribution}.
Point interactions require functions that may be discontinuous at the interaction point $x_0$. Consequently, the ordinary theory of distributions on $C_0^\infty(\mathbb R)$ must be replaced by a framework that allows discontinuous test functions and provides consistent notions of differentiation and multiplication. 
In what follows, we will summarize the results of Kurasov's work that are needed for our analysis. The proofs of these results can be found in \cite{kurasov1996distribution} and, therefore, will not be repeated here\footnote{Note that in \cite{kurasov1996distribution} the point potential is located at the origin. However, all of Kurasov's results can be straightforwardly extended to any finite point $x_0$.}. 

Let 
\begin{align}
    \varphi_{\pm}^{(n)}(x_0):=\lim_{x\to x_{0}^{\pm}}\varphi^{(n)}(x),
\end{align}
be the one-sided limits of $\varphi$ and its derivatives. Then the set of possibly discontinuous test functions is defined as
\begin{align}
    K:=\left\{\varphi\in C^{\infty}(\R\backslash\{x_0\}): \textrm{supp}( \varphi)\; \textrm{is compact}, \varphi_{\pm}^{(n)}(x_0)\;\textrm{exist and are finite}\;\forall n\in \N_{0} \right\}.
\end{align}

Distributions belong to the space of continuous linear functionals on $K$, denoted by $K'$, such that for any compact set $B\subset\R$ there exist constants $C$ and $n$ for which \cite{kurasov1996distribution} 
\begin{align}
    |f(\varphi)|
\leq
C \sum_{\alpha\leq n}
\sup_{x\neq x_0}
\left|
\left(\frac{d}{dx}\right)^{\alpha}\varphi
\right|,
\qquad
\varphi\in K,\quad \operatorname{supp}(\varphi)\subseteq B.
\end{align}

Since our goal is to analyze Sturm--Liouville differential operators in the framework of distribution theory, we need to define two operations: the derivative of a distribution and the product of a function and a distribution. 

For discontinuous test functions $\varphi\in K$ and for $f\in K'$, the distributional derivative is given by 
\begin{align}\label{7}
    (D_x f)(\varphi):=-f\left(\partial_x\varphi\right),
\end{align}
where $\partial_x\varphi$ is the ordinary derivative evaluated at any point $x$ except $x_0$, that is
\begin{align}
\partial_x\varphi=\varphi'(x)\quad\textrm{for}\quad x\in\R\backslash\{x_0\}. 
\end{align}
The ordinary product of a distribution and a smooth test function can be extended to define the product of a function $\vartheta\in K$ and a distribution $f\in K'$ as follows \cite{kurasov1996distribution} 
\begin{align}\label{13}
    f\vartheta(\varphi)=\vartheta f(\varphi):=f(\vartheta\varphi). 
\end{align}

The next step is to introduce the Dirac distribution $\delta_{x_0}$. The ordinary definition $\delta_{x_0}(\varphi)=\varphi(x_0)$ {\it cannot} be used since $\varphi$ is, in general, discontinuous at $x_0$. Following  \cite{kurasov1996distribution} we define the action of $\delta_{x_0}$ on functions in $K$ by
\begin{align}\label{9}
    \delta_{x_0}(\varphi):=\frac{\varphi_{+}(x_0)+\varphi_{-}(x_0)}{2}\equiv\{\varphi(x_0)\}.
\end{align}
Another distribution that will be needed in the calculations below is the distributional derivative of ${\bf 1}\in K'$ that is 
\begin{align}
    \beta_{x_0}(\varphi):=\varphi_{+}(x_{0})-\varphi_{-}(x_0)\equiv[\varphi(x_0)], 
\end{align}
which simply represents the {\it jump} of a function in $K$ across the point $x_0$. 

According to the definition in \eqref{7}, it is not very difficult to compute the action of the derivative $\delta'_{x_0}$ on functions $\varphi\in K$, that is
\begin{align}\label{10}
    \delta'_{x_0}(\varphi)\equiv (D_x\delta_{x_0})(\varphi)=-\delta_{x_0}(\partial_x\varphi)=-\{\varphi'(x_0)\}. 
\end{align}
Additionally, the same definition can be used to compute the distributional derivative of $\beta_{x_0}$
\begin{align}\label{13aa}
    \beta'_{x_0}(\varphi)=(D_x\beta_{x_0})(\varphi)=-\beta_{x_0}(\partial_x\varphi)=-[\varphi'(x_0)].
\end{align}

The preceding construction defines distributions, their derivatives and products on the test-function space $K$. For the Sturm--Liouville applications considered in this work, however, we also need to apply this machinery to piecewise-smooth functions that are not test functions and need not have compact support. This motivates the introduction of a larger class of functions $K_{ext}$ that can participate in the distributional calculus and can be multiplied by distributions in $K'$ \cite{kurasov1996distribution}
\begin{align}
    K_{ext}:=\left\{\varphi\in C^{\infty}(\R\backslash\{x_0\}):  \varphi\;\textrm{is bounded}, \varphi_{\pm}^{(n)}(x_0)\;\textrm{exist and are finite}\;\forall n\in \N_{0}\right \}.
\end{align}
Indeed, $\Psi\in K_{ext}$ is bounded and therefore locally integrable so it can be identified with a functional in $K'$. Therefore, the definition \eqref{7} gives the distributional derivative of $\Psi$. As for the product with a distribution in $K'$, one notices that $K\subseteq K_{ext}$ so the product of $\Psi\in K_{ext}$ and $\varphi\in K$ is $\Psi\varphi\in K$ and the action on the right-hand side of \eqref{13} is well-defined. 

By using \eqref{9} and by performing an integration by parts, the following result makes explicit the difference between the distributional derivative and the ordinary piecewise derivative of a function in $K_{ext}$.
\begin{lemma}[\cite{kurasov1996distribution}, Lemma 4]
    Let $\Psi\in K_{ext}$, then 
    \begin{align}\label{13a}
       D_x\Psi=\partial_x\Psi+\left[\Psi(x_0)\right]\delta_{x_{0}}+\left\{\Psi(x_0)\right\}\beta_{x_0}. 
    \end{align}
\end{lemma}

Since our goal is to analyze the Sturm--Liouville differential expression in the distributional framework, we need to evaluate the products $\delta_{x_0}\Psi$, $\beta_{x_0}\Psi$, and $\delta'_{x_0}\Psi$ with $\Psi\in K_{ext}$. 

For the first product, \eqref{13} allows one to prove \cite[Eq. 11]{kurasov1996distribution}
\begin{align}\label{14}
    \delta_{x_0}\Psi=\{\Psi(x_0)\}\delta_{x_0}+\frac{1}{4}[\Psi(x_0)]\beta_{x_0},\quad \Psi\in K_{ext}.
\end{align}
The product $\beta_{x_0}\Psi$ is not explicitly computed in \cite{kurasov1996distribution} and, therefore, we show its evaluation in the following
\begin{lemma}
    Let $\Psi\in K_{ext}$, then
    \begin{align}\label{14a}
\beta_{x_0}\Psi=[\Psi(x_0)]\delta_{x_0}+\{\Psi(x_0)\}\beta_{x_0}.
\end{align}
\begin{proof}
    Let $\varphi\in K$ and $\Psi\in K_{ext}$, then 
\begin{align}
    (\beta_{x_0}\Psi)(\varphi)&=[(\Psi\varphi)(x_0)]=\frac{\Psi_{+}(x_0)\varphi_{+}(x_0)}{2}-\frac{\Psi_{-}(x_0)\varphi_{-}(x_0)}{2}+\frac{\Psi_{+}(x_0)\varphi_{+}(x_0)}{2}-\frac{\Psi_{-}(x_0)\varphi_{-}(x_0)}{2}\nonumber\\
    &=\left(\frac{\Psi_{+}(x_0)+\Psi_{-}(x_0)}{2}\right)(\varphi_{+}(x_0)-\varphi_{-}(x_0))+(\Psi_{+}(x_0)-\Psi_{-}(x_0))\left(\frac{\varphi_{+}(x_0)+\varphi_{-}(x_0)}{2}\right)\nonumber\\
    &=\{\Psi(x_0)\}\beta_{x_0}(\varphi)+[\Psi(x_0)]\delta_{x_0}(\varphi),
\end{align}
which immediately gives the distributional identity \eqref{14a}. 
\end{proof}
\end{lemma}

\begin{remark}
It is worth noting that \eqref{14a} allows the distributional derivative in \eqref{13a} to be written in the form
\begin{align}
D_x\Psi=(\partial_x+\beta_{x_0})\Psi,
\end{align}
which makes explicit that $D_x$, unlike the ordinary derivative $\partial_x$, also encodes the {\it jump} of $\Psi$ at $x_0$ through $\beta_{x_0}$.
\end{remark}
A similar formula for the product $\delta'_{x_0}\Psi$ is provided in \cite{kurasov1996distribution}, although it is not explicitly proved there. The next lemma shows the details leading to it. 
\begin{lemma}
    Let $\Psi\in K_{ext}$ then
    \begin{align}\label{15}
        \delta'_{x_0}\Psi=-\{\Psi'(x_0)\}\delta_{x_0}+\{\Psi(x_0)\}\delta'_{x_0}-\frac{1}{4}[\Psi'(x_0)]\beta_{x_0}+\frac{1}{4}[\Psi(x_0)]\beta'_{x_0}.
    \end{align}
\end{lemma}
\begin{proof}
    Let $\varphi\in K$ and $\Psi\in K_{ext}$. By using the definition \eqref{7} we have
    \begin{align}\label{16}
        \left(\delta'_{x_0}\Psi\right)(\varphi)=\delta'_{x_0}\left(\Psi\varphi\right)=-\delta_{x_0}\left[\partial_x\left(\Psi\varphi\right)\right]=-\delta_{x_0}\left(\partial_x\Psi\varphi\right)-\delta_{x_0}\left(\Psi\partial_x\varphi\right).
    \end{align}
 Now, by recalling \eqref{13} and \eqref{14} we have, by taking into account \eqref{7},
 \begin{align}\label{17}
     \delta_{x_0}\left(\partial_x\Psi\varphi\right)&=\{\Psi'(x_0)\}\delta_{x_0}(\varphi)+\frac{1}{4}[\Psi'(x_0)]\beta_{x_0}(\varphi),\nonumber\\
      \delta_{x_0}\left(\Psi\partial_x\varphi\right)&=-\{\Psi(x_0)\}\delta'_{x_0}(\varphi)-\frac{1}{4}[\Psi(x_0)]\beta'_{x_0}(\varphi).
 \end{align}
 By substituting \eqref{17} into \eqref{16} one finds \eqref{15}.
\end{proof}

With the necessary notions of the theory of distributions for discontinuous functions relevant to our analysis in place, we can now introduce the Sturm--Liouville differential expression. Let $I=(a,b)$ with $-\infty\leq a<b\leq +\infty$, we consider the following Sturm--Liouville differential expression
\begin{equation}\label{2}
\rho=\frac{1}{r(x)}\left[-\frac{d}{dx}p(x)\frac{d}{dx}+q(x)\right],
\end{equation}
where the coefficient functions satisfy the following:
\begin{hypothesis}\label{Hyp1}
The Lebesgue measurable functions $p,q,r$ on $I\subseteq \mathbb{R}$ are such that
\\[1mm] 
$(i)$ \hspace*{1.1mm} $r>0$ a.e.~on $I$, $r\in L_{\textrm{loc}}(I,dx)$; \\[1mm] 
$(ii)$ \hspace*{.1mm} $p>0$ a.e.~on $I$, $1/p \in L_{\textrm{loc}}(I,dx)$; \\[1mm] 
$(iii)$ $q$ is real-valued a.e.~on $I$, $q\in L_{\textrm{loc}}(I,dx)$. 
\end{hypothesis}

The next step is to perturb the differential expression \eqref{2} by a $\delta_{x_0}$ and $\delta_{x_0}'$ potential, whose actions are defined in \eqref{9} and \eqref{10}, respectively. This is a non-trivial process and is worth describing in some detail.  

Denoting by $y^{[1]}(x)=p(x)y'(x)$ the quasi-derivative of $y(x)$, the standard maximal domain of the Sturm--Liouville differential expression \eqref{2} is 
\begin{align}\label{20}
  D_{\textrm{max}}=\left\{y\in L^{2}(I,rdx)|y,y^{[1]}\in AC_{\textrm{loc}}(I),\rho y\in L^{2}(I,rdx)\right\}.
\end{align}
Our goal is to introduce a potential localized at a finite point $x_0$. Functions $y\in D_{max}$ are locally absolutely continuous on $I$, as are their quasi-derivatives $y^{[1]}(x)$. This means that a point potential at any finite interior point $x_0$ can have {\it no effect} whatsoever on those functions. In other words, no point potential can affect functions in the domain \eqref{20} which then becomes inadequate for the analysis of the Sturm--Liouville differential expression in the presence of a point potential. 

This observation implies that in order to appropriately describe point potentials we need to extend the domain of admissible functions to include those that can be discontinuous at $x_0$ together with their quasi-derivative, \begin{align}\label{21}
  \mathcal{D}_{\textrm{max}}=\left\{\begin{array}{l} y\in L^{2}(I,rdx)|y,y^{[1]}\in AC_{\textrm{loc}}(I\backslash\{x_0\}),\rho y\in L^{2}(I,rdx),\\[1mm]
  \, y_{\pm}(x_0), y^{[1]}_{\pm}(x_0)\;\textrm{exist and are finite}
  \end{array}\right\}.
\end{align}
\begin{remark}
    Note that the domain $\mathcal{D}_{max}$ is a punctured version of $D_{max}$ in \eqref{20} supplemented by the assumption on the existence of the limits of $y$ and $y^{[1]}$ on both sides of $x_0$. This assumption is quite natural since, as one would expect, it allows the point potential to influence the behavior of the function $y$ at the point $x_0$ through the values  $y_{\pm}(x_0)$ and $y^{[1]}_{\pm}(x_0)$. If $y$ and/or $y^{[1]}$ were allowed to diverge arbitrarily close to  either side of $x_0$ then any point interaction would have no effect on the function (similar to what occurs when allowing continuity of $y$ and $y^{[1]}$ across $x_{0}$). 
\end{remark}

Since the domain of admissible functions has been extended to $\mathcal{D}_{max}$ in \eqref{21}, the ordinary derivative appearing in the Sturm--Liouville differential expression \eqref{2} is no longer well-defined as a classical derivative {\it in all of} $I$. In other words, it is only defined in $I\backslash\{x_0\}$. To obtain a differential expression defined globally on $I$ we replace the ordinary derivative in \eqref{2} with the distributional derivative \eqref{13a}, which encodes the possible discontinuity of the functions of $\mathcal{D}_{max}$, and consider (since $\mathcal{D}_{max}\subseteq L_{loc}(I)\hookrightarrow K'$) 
\begin{align}\label{22}
    \tau=\frac{1}{r(x)}\left[-D_xp(x)D_x+q(x)\right].
\end{align}

The differential expression \eqref{22} represents the appropriate object that can be perturbed by a point potential, and in particular, for our purposes, by $\delta_{x_0}$ and $\delta'_{x_0}$ potentials.

There are two ways to perform this perturbation that lead to two different expressions. In the first, one interprets the $\delta_{x_0}$ and $\delta_{x_0}'$ potentials as perturbations of the {\it potential term} $q(x)$ of the Sturm--Liouville expression, that is 
\begin{equation}\label{deltainterpretation}
\tau_{\gamma,\eta}=\frac{1}{r(x)}\left[-D_xp(x)D_x+q(x)+\gamma\delta_{x_0}+\eta\delta'_{x_0}\right],\quad \gamma,\eta\in\mathbb{R}.
\end{equation} 
In the second, the $\delta_{x_0}$ and $\delta_{x_0}'$ potentials are understood as perturbing the {\it whole Sturm--Liouville differential expression} \eqref{2} as
\begin{equation}\label{24}
\widetilde{\tau}_{\gamma,\eta}=\frac{1}{r(x)}\left[-D_xp(x)D_x+q(x)\right]+\gamma\delta_{x_0}+\eta\delta'_{x_0}.
\end{equation}

Let $f\in L^2(I,rdx)$ and $y\in\mathcal{D}_{max}$. Associated with the differential expressions \eqref{deltainterpretation} and \eqref{24}, we consider, respectively, the formal distributional equations
\begin{align}\label{25}
 -D_x(p(x)D_x y)+q(x)y+\gamma\delta_{x_0}y+\eta\delta'_{x_0}y=r f,\quad y\in\mathcal{D}_{max},   
\end{align}
and
\begin{align}\label{26}
 -D_x(p(x)D_xy)+q(x)y+\gamma\,r(x)\delta_{x_0}y+\eta \,r(x)\delta'_{x_0}y=r f,\quad y\in\mathcal{D}_{max}.    
\end{align}
Since $f\in L^2(I,rdx)$ and $r\in L_{loc}(I,dx)$, the product $rf\in L_{loc}(I,dx)$  defines a regular distribution. The formal expressions on the left-hand side of \eqref{25} and \eqref{26} become well-defined singular distributions only when all products and the distributional derivative are well-defined.
To this end one has the following:
\begin{lemma}\label{lm2.8}
    Let $y\in\mathcal{D}_{max}$ and let Hypothesis \eqref{Hyp1} hold. Then the left-hand-side of \eqref{25} is a well-defined distribution if  $p_{\pm}(x_0)$ exist, are finite, and $p_{\pm}(x_0)>0$. In addition, the left-hand-side of \eqref{26} is a well-defined distribution if $p_{\pm}(x_0)>0$, $r_{\pm}(x_0)$, and $r'_{\pm}(x_0)$ exist and are finite. 
\end{lemma}
\begin{proof}
Since $q(x), r(x)\in L_{\textrm{loc}}(I,dx)$, the products $q(x)y$ and $r(x)y$ with $y\in\mathcal{D}_{max}$ are simply ordinary distributions. For $y\in\mathcal{D}_{max}$, the singular distribution $\gamma\delta_{x_0}y$ is well-defined according to the definition \eqref{14}. According to the formula \eqref{15}, the singular distribution $\eta\delta'_{x_0}y$, however, needs $y'_{\pm}(x_0)$ to exist and be  finite. Since $y^{[1]}_{\pm}(x_0)$ exist and are finite for functions $y\in\mathcal{D}_{max}$, a sufficient condition for $y'_{\pm}(x_0)$ to exist and be finite is for $p_{\pm}(x_0)$ to exist, be finite, and nonzero. Since by Hypothesis \ref{Hyp1}, $p(x)>0$, we can say, in particular, that $p_{\pm}(x_0)>0$.    

To analyze the product $pD_{x}y$, it is necessary to compute it explicitly. For $\varphi\in K$, using \eqref{13a}, we obtain
\begin{align}
    (pD_xy)(\varphi)=(p\partial_xy)(\varphi)+\{y(x_0)\}(p\beta_{x_0})(\varphi)+[y(x_0)](p\delta_{x_0})(\varphi).
\end{align}
Although the multiplication rule \eqref{13} is defined for multipliers belonging to $K$, the products $(p\beta_{x_0})$ and $(p\delta_{x_0})$ can be defined under the weaker assumption that the one-sided limits $p_\pm(x_0)$ exist and are finite. Indeed, for every $\varphi\in K$, we may therefore define

\begin{align}
    (p\beta_{x_0})(\varphi):=\beta_{x_0}(p\varphi),\quad (p\delta_{x_0})(\varphi):=\delta_{x_0}(p\varphi).
\end{align}
Using \eqref{14} and \eqref{14a} we get
\begin{align}\label{33}
    pD_xy=y^{[1]}+\mathcal{A}(p,y)\delta_{x_0}+\mathcal{B}(p,y)\beta_{x_0},
\end{align}
with 
\begin{align}\label{31}
 \mathcal{A}(p,y)=[(py)(x_0)]=[y(x_0)]\{p(x_0)\}+\{y(x_0)\}[p(x_0)],\nonumber\\
 \mathcal{B}(p,y)=\{(py)(x_0)\}=\{y(x_0)\}\{p(x_0)\}+\frac{1}{4}[y(x_0)][p(x_0)],
\end{align}
and $y^{[1]}$ should be intended as the quasi-derivative evaluated at $x\in\R\backslash\{x_0\}$. Thus provided that the limits of $p(x)$ from both sides of $x_0$, that is $p_{\pm}(x_0)$, exist and are finite, the expression \eqref{31} shows that the product $pD_xy$ is a well-defined singular distribution. The distributional derivative of \eqref{33} gives
\begin{align}
    D_{x}(pD_xy)=D_x\left(y^{[1]}\right)+\mathcal{A}(p,y)\delta'_{x_0}+\mathcal{B}(p,y)\beta'_{x_0}.
\end{align}
By applying formula \eqref{13a} to the first term we obtain
\begin{align}\label{40}
 D_{x}(pD_xy)=\partial_x\left(y^{[1]}\right)+\left[y^{[1]}(x_0)\right]\delta_{x_0}+\left\{y^{[1]}(x_0)\right\}\beta_{x_0}+\mathcal{A}(p,y)\delta'_{x_0}+\mathcal{B}(p,y)\beta'_{x_0},  
\end{align}
which is, in fact, well-defined since the limits $y^{[1]}_{\pm}(x_{0})$ exist and are finite.

The last terms to analyze are $r(x)\delta_{x_0}y$ and $r(x)\delta'_{x_0}y$ in \eqref{26}. Since $r(x)\in L_{loc}(I,dx)$, we cannot in general apply the definition of product in \eqref{13} to compute $r(x)\delta_{x_0}y$. However, this product can still be defined as long as $r_{\pm}(x_0)$ exist and are finite. In fact, in this case by using \eqref{14} we have for $\varphi\in K$
\begin{align}
    (r\delta_{x_0}y)(\varphi)=\delta_{x_0} (ry\varphi)=\{r(x_0)\}\delta_{x_0}(y\varphi)+\frac{1}{4}[r(x_0)]\beta_{x_{0}}(y\varphi).
\end{align}
Applying equation \eqref{31}, with $p$ replaced by $r$, allows us to obtain
\begin{align}\label{34}
    r\delta_{x_0}y=\{r(x_0)\}\delta_{x_0}y+\frac{1}{4}[r(x_0)]\beta_{x_{0}}y=\mathcal{B}(r,y)\delta_{x_0}+\frac{1}{4}\mathcal{A}(r,y)\beta_{x_0}.
\end{align}
Once again, formula \eqref{13} cannot in general be applied to evaluate $r(x)\delta'_{x_0}y$ since $r(x)y(x)\varphi(x)$ might not be in $K$. However, the product can be defined as long as $r_{\pm}(x_0)$ and $r_{\pm}'(x_0)$ exist and are finite. Under these assumptions we have, by using \eqref{15} and $\varphi\in K$, 
\begin{align}
  (r(x)\delta'_{x_0}y)(\varphi)=\delta'_{x_0}(ry\varphi)&= -\{r'(x_0)\}\delta_{x_0}(y\varphi)+\{r(x_0)\}\delta'_{x_0}(y\varphi)\nonumber\\
  &-\frac{1}{4}[r'(x_0)]\beta_{x_0}(y\varphi)+\frac{1}{4}[r(x_0)]\beta'_{x_0}(y\varphi),
  \end{align}
which gives
\begin{align}\label{37a}
    r(x)\delta'_{x_0}y&= -\{r'(x_0)\}\delta_{x_0}y+\{r(x_0)\}\delta'_{x_0}y-\frac{1}{4}[r'(x_0)]\beta_{x_0}y+\frac{1}{4}[r(x_0)]\beta'_{x_0}y. 
\end{align}
By recalling that $\delta_{x_0}y$ and $\delta'_{x_0}y$ are well-defined singular distributions for $y\in\mathcal{D}_{max}$ and $p_{\pm}(x_0)>0$, the results \eqref{34} and \eqref{37a} imply that the products $r(x)\delta_{x_0}y$ and $r(x)\delta'_{x_0}y$ are well-defined singular distributions provided that $r_{\pm}(x_0)$ and $r'_{\pm}(x_0)$ exist and are finite.   
\end{proof}

\begin{remark}
    An interesting feature to note is that even when the Sturm--Liouville differential expression is unperturbed by a $\delta$ and/or $\delta'$ potential, the term \eqref{40} shows that it will still develop singular distributions. This is not surprising since we are allowing the differential expression to act on discontinuous functions.   
\end{remark}

The calculations performed in the proof of the previous lemma give an indication of which of the two differential expressions, \eqref{deltainterpretation} or \eqref{24}, should be regarded as the appropriate description of a perturbation of a Sturm--Liouville differential expression by a $\delta$ and/or $\delta'$ potential.

In equation \eqref{25}, the $\delta_{x_0}$ and $\delta'_{x_0}$ describe point potentials at $x_0$ with {\it strengths} $\gamma$ and $\eta$, respectively. In \eqref{26}, the multiplication by $r(x)$ generates, as shown in \eqref{34} and \eqref{37a}, a number of spurious terms. For instance, let us consider one of the most regular cases, namely the case where $r(x)$, $r'(x)$, and $y(x)$ are continuous at $x_0$. Equation \eqref{34} shows that $\delta_{x_0}$ appears multiplied by the factor $r(x_0)$. This implies that the strength of the potential becomes $\bar\gamma=\gamma r(x_0)$ and, hence, is dependent on the position $x_0$. In addition, with the same assumptions, \eqref{37a} shows, for example, that a $\delta'_{x_0}$-potential generates a $\delta_{x_0}$-potential at the same point with strength $r'(x_0)$ even when a $\delta_{x_0}$-potential was originally absent. Because of the unusual behavior of the point potentials in \eqref{26}, we adopt the following definition:
\begin{definition}\label{def2.9}
    A Sturm--Liouville differential expression is said to be perturbed by a $\delta$ and/or $\delta'$ potential at $x_0$ when the perturbation is introduced in the potential term. The resulting differential expression is given by \eqref{deltainterpretation}.
\end{definition}

With the definition in place, we can now focus on the analysis of the expression \eqref{25}.
Recall that in order to properly describe the perturbation of the Sturm--Liouville expression by the $\delta$ and $\delta'$ point interactions we had to extend \eqref{2} to a singular distribution, given by the left-hand-side of \eqref{25}, acting on discontinuous test functions. Our goal is now to recover an ordinary Sturm--Liouville differential expression acting in $L^{2}(I,rdx)$ from the distributional expression in \eqref{25}.

For this purpose, we need to explicitly compute the left-hand-side of equation \eqref{25}. Most of the terms have already been computed earlier when outlining Kurasov's theory of distributions for discontinuous test functions. By using the expression in \eqref{40} and the products \eqref{14} and \eqref{15}, the equality \eqref{25} becomes
\begin{align}\label{41}
   -\partial_x\left(y^{[1]}\right)+q(x)y+\left(-\left[y^{[1]}(x_0)\right]+\gamma\{y(x_0)\}-\eta\{y'(x_0)\}\right)\delta_{x_0}+\left(-\mathcal{A}(p,y)+\eta\{y(x_0)\}\right)\delta'_{x_0}\nonumber\\
   +\left(-\left\{y^{[1]}(x_0)\right\}+\frac{\gamma}{4}[y(x_0)]-\frac{\eta}{4}[y'(x_0)]\right)\beta_{x_0}+\left(-\mathcal{B}(p,y)+\frac{\eta}{4}[y(x_0)]\right)\beta'_{x_0}=rf.
\end{align}

The first step consists in restricting the action of the expression \eqref{41} to the space of ordinary test functions $C_{0}^{\infty}(\R)$. This is justified by the fact that when the point interactions are absent, that is $\gamma=\eta=0$, one expects $y(x)$ and $y^{[1]}(x)$ to be continuous at $x_0$ and the expression \eqref{41} to reduce to the equality of two ordinary distributions. In fact, if the test functions were allowed to be discontinuous in this limiting case, then the term multiplying $\delta_{x_0}$ on the left-hand-side of \eqref{41} vanishes, but the terms containing $\delta'_{x_0}$, $\beta_{x_0}$, and $\beta'_{x_0}$ could remain. This implies that some of the singular terms are an artifact of the use of discontinuous test functions rather than a genuine manifestation of the presence of point interactions (see also footnote 1 in \cite[Thm. 1]{kurasov1996distribution}). Therefore, by restricting the action of \eqref{41} to $\varphi\in C_{0}^{\infty}(\R)\subset K$ and by noting that $\beta_{x_0}(\varphi)=\beta'_{x_0}(\varphi)=0$ we obtain
\begin{align}\label{42}
   -\partial_x\left(y^{[1]}\right)+q(x)y+\left(-\left[y^{[1]}(x_0)\right]+\gamma\{y(x_0)\}-\eta\{y'(x_0)\}\right)\delta_{x_0}+\left(-\mathcal{A}(p,y)+\eta\{y(x_0)\}\right)\delta'_{x_0}=rf.
\end{align}

The next step is to determine for which functions $y\in\mathcal{D}_{max}$ the expression \eqref{42} holds as an identity in $K'$. Since $rf\in L^{1}_{loc}(I,dx)$ can be identified with a regular distribution and the left-hand-side is a singular distribution, \eqref{42} becomes an identity in $K'$ only for those $y\in\mathcal{D}_{max}$ that satisfy the following {\it matching conditions}
\begin{align}\label{43}
  \left[y^{[1]}(x_0)\right]-\gamma\{y(x_0)\}+\eta\{y'(x_0)\}&=0,\nonumber\\
  [(py)(x_0)]-\eta\{y(x_0)\}&=0,
\end{align}
where the last equation has been obtained by using the definition of $\mathcal{A}(p,y)$ in \eqref{31}. 

The matching conditions \eqref{43} define a subset of admissible functions $y\in\mathcal{D}_{max}$ that is still too large. Indeed, when the point potential is absent, that is $\gamma=\eta=0$, the matching conditions \eqref{43} must reduce to conditions that guarantee the continuity of $y(x)$ and $y^{[1]}(x)$ across the point $x_0$ so that the appropriate domain becomes $D_{max}$ in \eqref{20}. We refer to this condition as the {\it zero-interaction limit}. However, when $\gamma=\eta=0$, \eqref{43} reduces to
\begin{align}
 \left[y^{[1]}(x_0)\right]=0,\quad \textrm{and}\quad  [(py)(x_0)]=0.   
\end{align}
The last condition {\it does not} imply continuity of $y$ across $x_0$ unless $p_{+}(x_0)=p_{-}(x_0)$. Additionally, if $p_{+}(x_0)=p_{-}(x_0)=0$, the second condition is vacuous and $y(x)$ could still remain discontinuous at $x_0$. However, according to Lemma \ref{lm2.8}, $p_{\pm}(x_0)>0$ and, therefore, in order to ensure that in the absence of point interactions, $y(x)$ and $y^{[1]}(x)$ are locally absolutely continuous at any interior point of $I$, including in particular $x_0$, we will henceforth assume that $p_{+}(x_0)=p_{-}(x_0)=\mathfrak{p}>0$.

When the matching conditions \eqref{43} are satisfied, the identity in \eqref{42} implies that the ordinary Sturm--Liouville expression \eqref{2} satisfies 
$\rho y\in L^{2}(I,rdx)$ when $y\in\mathcal{D}_{max}$ under the conditions \eqref{43}. This construction serves as the proof for the following:
\begin{lemma}\label{th2.1}
    Let Hypothesis \ref{Hyp1} hold and suppose that the one-sided limits $p_{\pm}(x_0)$ exist and are finite, with $p_{+}(x_0)=p_{-}(x_0)=\mathfrak{p}>0$. Then the Sturm--Liouville differential expression with the singular interaction at $x_0$
    \begin{align}
        \tau_{\gamma,\eta}=\frac{1}{r(x)}\left[-D_xp(x)D_x+q(x)+\gamma\delta_{x_0}+\eta\delta'_{x_0}\right],\nonumber
    \end{align}
    coincides with the ordinary Sturm--Liouville differential expression $\rho$ in \eqref{2} defined on the domain
\begin{align}
\mathcal{D}_{\gamma,\eta}
=\left\{y\in\mathcal{D}_{\max}\;\middle|\;
\begin{aligned}
\left[y^{[1]}(x_0)\right]-\gamma\{y(x_0)\}
+\frac{\eta}{\mathfrak{p}}\left\{y^{[1]}(x_0)\right\} &= 0,\\
[y(x_0)]\mathfrak{p}-\eta\{y(x_0)\} &= 0
\end{aligned}
\right\}.
\label{eq:Dgammaeta}
\end{align}
\end{lemma}
Lemma~\ref{th2.1} identifies the interface conditions at $x_0$ induced by the distributional perturbation $\gamma\delta_{x_0}+\eta\delta'_{x_0}$. We now show that, when combined with the prescribed self-adjoint conditions at the endpoints of $I$, these interface conditions determine a self-adjoint restriction of the maximal Sturm--Liouville operator on the punctured interval. 
\begin{theorem}\label{th2.11}
    Let Hypothesis \ref{Hyp1} hold and assume that the one-sided limits $p_{\pm}(x_0)$ exist and are finite, with $p_{+}(x_0)=p_{-}(x_0)=\mathfrak{p}>0$. Let $\mathcal{D}_{max}^{a,b}$ consist of functions in $\mathcal{D}_{max}$ satisfying prescribed self-adjoint boundary conditions at the endpoints of $I = (a,b)$, whenever these conditions are required. Denote by $T^{a,b}_{max}$ the operator
    \begin{align}
        T_{max}^{a,b}y=\rho y,\quad
        y\in\mathcal{D}^{a,b}_{max}.
    \end{align}
    Then the singular perturbation $\gamma\delta_{x_0}+\eta\delta'_{x_0}$ of $\rho$ at $x_0$
    determines the self-adjoint restriction $T_{\gamma,\eta}$ of $T^{a,b}_{max}$ defined by
    \begin{align}
&T_{\gamma,\eta}y=\rho y, \nonumber\\[1mm]
&y\in\mathcal{D}_{\gamma,\eta}
=
\left\{
y\in\mathcal{D}^{a,b}_{\max}\;\middle|\;
\begin{pmatrix}
y_+(x_0)\\
y^{[1]}_+(x_0)
\end{pmatrix}
=
\begin{pmatrix}
\frac{2\mathfrak{p}+\eta}{2\mathfrak{p}-\eta} & 0\\ \frac{4\mathfrak{p}^2\gamma}{4\mathfrak{p}^2-\eta^2} & \frac{2\mathfrak{p}-\eta}{2\mathfrak{p}+\eta}
\end{pmatrix}
\begin{pmatrix}
y_-(x_0)\\
y^{[1]}_-(x_0)
\end{pmatrix}
\right\},
\label{eq:Tgammaeta}
\end{align}
when $2\mathfrak{p}\neq \pm\eta$. When $2\mathfrak{p}=\pm\eta$ we have, instead,
\begin{align}\label{48}
&T_{\gamma,\pm2\mathfrak{p}}y=\rho y, \nonumber\\[1mm]
&y\in\mathcal{D}_{\gamma,\pm2\mathfrak{p}}
=
\left\{
y\in\mathcal{D}^{a,b}_{\max}\;\middle|\;
\begin{aligned}
&y_-(x_0)=0,\quad
\gamma y_+(x_0)-4y_+^{[1]}(x_0)=0,
&&\text{for }\eta=2\mathfrak{p},\\
&\gamma y_-(x_0)+4y_-^{[1]}(x_0)=0,\quad
y_+(x_0)=0,
&&\text{for }\eta=-2\mathfrak{p}
\end{aligned}
\right\}.
\end{align}
\end{theorem}
\begin{proof}
Whenever $2\mathfrak{p}\neq\pm\eta$, the matching conditions in \eqref{eq:Dgammaeta} can be rewritten in matrix form as \begin{equation}\label{eq:deltadeltaprimematrix}
\begin{pmatrix}
y_+(x_0) \\ y^{[1]}_+(x_0)
\end{pmatrix}
=\begin{pmatrix}
\frac{2\mathfrak{p}+\eta}{2\mathfrak{p}-\eta} & 0\\ \frac{4\mathfrak{p}^2\gamma}{4\mathfrak{p}^2-\eta^2} & \frac{2\mathfrak{p}-\eta}{2\mathfrak{p}+\eta}
\end{pmatrix}\begin{pmatrix}
y_-(x_0) \\ y^{[1]}_-(x_0)
\end{pmatrix},\quad 2\mathfrak{p}\neq\pm\eta,\quad \gamma,\eta\in\mathbb{R}.
\end{equation} 
 It is straightforward to check that the matrix of the matching conditions in \eqref{eq:Tgammaeta} belongs to $SL(2,\R)$ and, therefore, the contribution of functions in $\mathcal{D}_{\gamma,\eta}$ at $x_0$ to Green's identity vanishes. Since, in addition, functions $y\in\mathcal{D}_{\gamma,\eta}$ satisfy self-adjoint boundary conditions at the endpoints of $I$, when required, $T_{\gamma,\eta}$ is a self-adjoint restriction of $T^{a,b}_{max}$.

The exceptional cases $2\mathfrak{p}=\pm\eta\neq0$ correspond, instead, to the separated boundary conditions imposed on functions $y\in\mathcal{D}^{a,b}_{max}$
\begin{align}\label{49}
& y_-(x_0)=0,\quad  \gamma y_+(x_0)=4 y_+^{[1]}(x_0),\nonumber\\
& \gamma y_-(x_0)=-4 y_-^{[1]}(x_0),\quad y_+(x_0)=0,\quad \gamma\in\mathbb{R},
\end{align}
respectively. Since, once again, for functions $y\in\mathcal{D}_{\gamma,\pm2\mathfrak{p}}$ the contribution to Green's identity vanishes at $x_0$ and  the boundary conditions, when required, at the endpoints of $I$ are self-adjoint, then $T_{\gamma,\pm2\mathfrak{p}}$ defines a self-adjoint restriction of $T^{a,b}_{max}$.      
\end{proof}
\begin{remark}
    Interestingly, when $\gamma=0$, the separated conditions \eqref{49} become a mix of Dirichlet and Neumann boundary conditions on either side of $x_0$. So while point potentials are typically associated with coupled boundary conditions at the support of the point interaction, this shows that in these exceptional cases, a $\delta$-$\delta'$ interaction for a general Sturm--Liouville operator is in fact described by separated boundary conditions.

In addition, we would like to point out that the matching conditions \eqref{eq:deltadeltaprimematrix} can be rewritten as 
    \begin{align}
        \begin{pmatrix}
y_+(x_0) \\ y^{\prime}_+(x_0)
\end{pmatrix}
=\begin{pmatrix}
\frac{2+\tilde\eta}{2-\tilde\eta} & 0\\ \frac{4\tilde\gamma}{4-\tilde\eta^2} & \frac{2-\tilde\eta}{2+\tilde\eta}
\end{pmatrix}\begin{pmatrix}
y_-(x_0) \\ y^{\prime}_-(x_0)
\end{pmatrix},\quad 2\neq\pm\tilde\eta,\quad \tilde\gamma,\tilde\eta\in\mathbb{R}.
    \end{align}
 These conditions coincide with those for a second derivative perturbed by a $\delta_{x_0}$ and $\delta'_{x_0}$ potentials with {\it modified} strengths $\tilde\gamma=\gamma/\mathfrak{p}$ and $\tilde\eta=\eta/\mathfrak{p}$, respectively (cf. \cite[Thm. 1]{kurasov1996distribution}). The rescaling of the coupling constants, however, depends on the position of the $\delta_{x_0}$ and $\delta'_{x_0}$ potentials, a feature that does not occur in the standard second derivative case. 
\end{remark}
Theorem \ref{th2.11} shows that when $p_{+}(x_0)=p_{-}(x_0)=\mathfrak{p}>0$ one can define the $\delta_{x_0}$ and $\delta'_{x_0}$ interactions in terms of the boundary conditions \eqref{eq:deltadeltaprimematrix} (or \eqref{49} whenever $2\mathfrak{p}=\pm\eta$) that characterize the corresponding self-adjoint restrictions $T_{\gamma,\eta}$ of $T^{a,b}_{max}$. The additional conditions on the function $p(x)$ had to be imposed to ensure that the distributional expression \eqref{25} (and consequently \eqref{41}) is well defined and that the matching conditions recover the unperturbed Sturm--Liouville operator in the zero-interaction limit. These conditions do not appear in the standard Sturm--Liouville theory where $p(x)$ is required to satisfy only $(ii)$ of Hypothesis \ref{Hyp1}.

This observation suggests a way to extend the notion of $\delta_{x_0}$ and $\delta'_{x_0}$ interactions beyond the class of coefficients for which the preceding distributional construction is well defined. In fact, as mentioned above, the additional assumptions on $p(x)$ are needed only in order to arrive at a well-defined distributional expression \eqref{41} from which the matching conditions at $x_0$ arose. Once these conditions have been obtained, they determine self-adjoint restrictions $T_{\gamma,\eta}$ of $T^{a,b}_{max}$, independently of the distributional calculation that led to them. We may therefore take the corresponding self-adjoint realizations as the {\it definition} of the $\delta_{x_0}$ and $\delta'_{x_0}$ interactions also when $p(x)$ does not possess the one-sided limits required in Theorem~\ref{th2.11}. In this more general setting, the terminology $\delta_{x_0}$ and $\delta'_{x_0}$ refers to the prescribed matching conditions, rather than to an explicit distributional perturbation of the Sturm--Liouville expression.

We, therefore, propose the following definition

\begin{definition}\label{def2.14}
    Let Hypothesis \ref{Hyp1} hold. Then the Sturm--Liouville operator corresponding to the differential expression \eqref{2} perturbed by a $\delta$-$\delta'$ interaction with parameters $(\gamma,\varkappa)$ is defined as the self-adjoint restriction $T_{(\gamma,\varkappa)}$ of $T^{a,b}_{max}$ given by 
     \begin{align}
&T_{(\gamma,\varkappa)}y=\rho y, \nonumber\\[1mm]
&y\in\mathcal{D}_{(\gamma,\varkappa)}
=
\left\{
y\in\mathcal{D}^{a,b}_{\max}\;\middle|\;
\begin{pmatrix}
y_+(x_0)\\
y^{[1]}_+(x_0)
\end{pmatrix}
=
\begin{pmatrix}
\frac{2+\varkappa}{2-\varkappa} & 0\\ \frac{4\gamma}{4-\varkappa^2} & \frac{2-\varkappa}{2+\varkappa}
\end{pmatrix}
\begin{pmatrix}
y_-(x_0)\\
y^{[1]}_-(x_0)
\end{pmatrix}
\right\}, \label{52}
\end{align}
when $\varkappa\neq \pm2$. For the exceptional values
\(\varkappa=\pm2\), the corresponding self-adjoint restrictions are, instead, defined by 
\begin{align}
&T_{(\gamma,\pm2)}y=\rho y, \nonumber\\[1mm]
&y\in\mathcal{D}_{(\gamma,\pm2)}
=
\left\{
y\in\mathcal{D}^{a,b}_{\max}\;\middle|\;
\begin{aligned}
&y_-(x_0)=0,\quad
\gamma y_+(x_0)-4y_+^{[1]}(x_0)=0,
&&\text{for }\varkappa=2,\\
&\gamma y_-(x_0)+4y_-^{[1]}(x_0)=0,\quad
y_+(x_0)=0,
&&\text{for }\varkappa=-2
\end{aligned}
\right\}. \label{53}
\end{align}

Moreover, we define the Sturm--Liouville operator corresponding to the differential expression \ref{2} perturbed by a $\delta$ (resp. $\delta'$) interaction with parameter $\gamma$ (resp. $\varkappa$) to be the self-adjoint restriction $T_{(\gamma,0)}$ as in \ref{52} (resp. $T_{(0,\varkappa)}$ as in \ref{52} or \ref{53}) of $T_{\text{max}}^{a,b}$.\footnote{Certainly, if one wanted instead to define a $\delta'$-interaction in the manner of \cite{albeverio, gesztesy87}, one would simply write down a formula for the domain analogous to that given in \ref{52} with $\varkappa = 0$, but replacing the matrix found there with its transpose. As stated in the introduction, this is not the perspective we take in this work.}
\end{definition}

\begin{remark}
    The parameter $\gamma$ corresponds to the strength of the $\delta$ interaction, as in Theorem \ref{th2.11}. When $p_{+}(x_0)=p_{-}(x_0)=\mathfrak{p}>0$, the parameter $\varkappa$ corresponds to the strength of the $\delta'$ interaction, divided by $\mathfrak{p}$. In other words, the self-adjoint operator $T_{(\gamma,\varkappa)}$ defined in Definition \ref{def2.14} corresponds in this case to the singular perturbation $\gamma \delta_{x_0}+\eta \delta_{x_0}'$ where $\eta := \varkappa \mathfrak{p}$.
\end{remark}
It is important to mention that there are alternatives to the one proposed in Definition \ref{def2.14} that one could formulate. For instance, since the matching conditions \eqref{eq:deltadeltaprimematrix}  can be rewritten as 
\begin{align}
    \begin{pmatrix}
y_+(x_0)\\
y^{[1]}_+(x_0)
\end{pmatrix}
=
\begin{pmatrix}
\frac{2+(\eta/\mathfrak{p})}{2-(\eta/\mathfrak{p})} & 0\\ \frac{4\gamma}{4-(\eta/\mathfrak{p})^2} & \frac{2-(\eta/\mathfrak{p})}{2+(\eta/\mathfrak{p})}
\end{pmatrix}
\begin{pmatrix}
y_-(x_0)\\
y^{[1]}_-(x_0)
\end{pmatrix},
\end{align}
the quantity $\eta/\mathfrak{p}$ could be replaced with a suitable one that is defined whenever $1/p\in L_{loc}(I,dx)$. One choice is to consider a small neighborhood $\mathcal{I}_{\varepsilon}$ of $x_0$ and define a modified coupling constant as follows
\begin{align}\label{55}
    \bar{\eta}=\frac{\eta}{|\mathcal{I}_{\varepsilon}|}\int_{\mathcal{I}_{\varepsilon}}\frac{dx}{p(x)},
\end{align}
and use $\gamma$ and $\bar{\eta}$ as parameters for the self-adjoint restrictions of $T_{max}^{a,b}$. The quantity $\bar{\eta}$ represents a local average of $1/p(x)$ multiplied by $\eta$. By the Lebesgue differentiation theorem, as $I_\varepsilon$ shrinks to $x_0$, we have $\bar{\eta}\to\eta/p(x_0)$ for almost every $x_0\in I$. The parameter $\bar{\eta}$ defined in \eqref{55} depends on the size of the neighborhood $\mathcal{I}_{\varepsilon}$ and can change when $x_0$ changes. Moreover, since $1/p\in L_{loc}(I,dx)$, the limit of $\bar{\eta}$ as $\varepsilon\to 0$ need not exist at a particular $x_0$. 
Other similar definitions encounter the same problem. The parameter that replaces $\eta/\mathfrak{p}$ has to be dependent on the position. This dependence originates from the structure of the Sturm--Liouville expression itself. Unlike the Schr\"{o}dinger case, where the principal part is simply a second derivative, the Sturm--Liouville expression involves the derivative of the quasi-derivative. Consequently, the coefficient $p$ enters explicitly into the interface conditions associated with the $\delta'_{x_0}$-interaction, whereas no such dependence appears for the $\delta_{x_0}$-interaction. This approach, focused on finding a suitable replacement for the ratio $\eta/\mathfrak{p}$, is guided by the intention of preserving the distributional interpretation of the point interactions. An alternative is to abandon this requirement and adopt a purely operator-theoretic point of view.

Accordingly, in Definition \ref{def2.14}, $\varkappa$ is taken as the intrinsic restriction parameter and coupling constant for the $\delta'_{x_0}$-interaction when Hypothesis \ref{Hyp1} holds. This choice is more closely aligned with the operator-theoretical interpretation of the $\delta_{x_0}$ and $\delta'_{x_0}$ point interactions.

\begin{remark} 
We would like to point out that if only the $\delta$-interaction is present, and the coefficient functions $p,q,r$ are symmetric on the interval $(a,b)$ about the support of the interaction, $x_0$, with either $(a,b)=\mathbb{R}$ or both $a,b$ finite with $x_0=(b+a)/2$, then the full interval problem is unitarily equivalent to the direct sum of two half-interval problems by \cite{FS25}. In particular, following the proof of \cite[Thm. 4.4]{FS25}, one can show that the self-adjoint realization in $L^2((a,b),rdx)$ associated with the coupled boundary conditions in \eqref{52} (with $\varkappa = 0$), under these symmetry assumptions, is in fact unitarily equivalent to the direct sum
\begin{equation}
    T^+_\pi \oplus T^+_{\alpha'},\quad \cot(\alpha')=-\gamma/2,\ \alpha'\in(0,\pi),
\end{equation}
in $L^2((x_0,b),rdx)\oplus L^2((x_0,b),rdx)$.
Here the superscript $+$ indicates that the operator is now defined on $L^2((x_0,b),rdx)$ and the subscript denotes the separated boundary condition applied at $x=x_0$ defined via
\begin{equation}
\cos(\alpha)f(x_0)+\sin(\alpha)f^{[1]}(x_0)=0,\quad \alpha\in(0,\pi],
\end{equation}
which, with the choice of $\cot(\alpha')=-\gamma/2$, becomes the Robin condition $f^{[1]}(x_0)=(\gamma/2) f(x_0)$.

This illustrates that a $\delta$-interaction can effectively decouple such symmetric problems. However, this cannot happen in the presence of a $\delta'$-interaction as the diagonal elements of the coupled boundary conditions in \eqref{52} (with $\gamma = 0$) must be equal for this phenomenon to occur by \cite[Prop. 4.2]{FS25}.
\end{remark}

\section{A \texorpdfstring{$\delta^{[1]}_{x_0}$}{delta} point interaction and \texorpdfstring{$\beta$}{beta}-type matching conditions} \label{Sec3}

In the framework of Sturm--Liouville theory, one could introduce a point interaction, absent in the Schr\"{o}dinger setting, which represents the analogue of a $\delta'_{x_0}$ point interaction but involving the quasi-derivative. To introduce this interaction, we consider the space of discontinuous test functions
\begin{align}
    \tilde K=\left\{\varphi\in C^{\infty}(\R\backslash\{x_0\})\;|\; \textrm{supp}( \varphi)\; \textrm{is compact}, \varphi_{\pm}(x_0),\varphi_{\pm}^{[1]}(x_0)\;\textrm{exist and are finite}\right\},
\end{align}  
and the space $\tilde K'$ of continuous linear functionals on $\tilde K$. Then we have
\begin{definition}\label{def3.1}
    Let $\varphi\in \tilde K$, then $\delta^{[1]}_{x_0}$ is the distribution in $\tilde K'$ defined as
    \begin{align}\label{59}
    \delta_{x_0}^{[1]}(\varphi)=-\left\{\varphi^{[1]}(x_0)\right\}.
\end{align}
\end{definition}

For the ensuing analysis we also need to consider the following functional
\begin{definition}\label{def3.3}
    Let $\varphi\in \tilde K$, then $\beta^{[1]}_{x_0}$ is the distribution in $\tilde K'$ defined as
    \begin{align}
    \beta^{[1]}_{x_0}(\varphi)=-[\varphi^{[1]}(x_0)].
\end{align}
\end{definition}
Following Definition \ref{def2.9}, we introduce the perturbation $\delta^{[1]}_{x_0}$ in the potential term of \eqref{22}. The differential expression we consider is then 
\begin{align}\label{64}
    \tau_{\gamma,\eta,\mu}=\frac{1}{r(x)}\left[-D_xp(x)D_x+q(x)+\gamma \delta_{x_0}+\eta\delta'_{x_0}+\mu\delta^{[1]}_{x_0}\right],\quad \gamma,\eta,\mu\in\R.
\end{align}
For $f\in L^2(I,rdx)$ and $y\in\mathcal{D}_{max}$, the expression \eqref{64} is used to construct the formal distributional equation
\begin{align}\label{65}
 -D_x(p(x)D_x y)+q(x)y+\gamma\delta_{x_0}y+\eta\delta'_{x_0}y+\mu\delta^{[1]}_{x_0}y=r f,\quad y\in\mathcal{D}_{max}.   
\end{align}
All the terms appearing in \eqref{65} have been computed in the previous section except for the product $\delta^{[1]}_{x_0}y$. By using Definitions \ref{def3.1},  \ref{def3.3}, and formula \eqref{14} we have
\begin{align}\label{66}
    \left(\delta_{x_0}^{[1]}y\right)(\varphi)&=-\left\{\left(y^{[1]}\varphi\right)(x_0)\right\}-\left\{\left(\varphi^{[1]}y\right)(x_0)\right\}\nonumber\\
    &=-\left\{y^{[1]}(x_0)\right\}\delta_{x_0}(\varphi)+\left\{y(x_0)\right\}\delta^{[1]}_{x_0}(\varphi)-\frac{1}{4}\left[y^{[1]}(x_0)\right]\beta_{x_0}(\varphi)+\frac{1}{4}\left[y(x_0)\right]\beta^{[1]}_{x_0}(\varphi).
\end{align}
We now assume that $p_{\pm}(x_0)>0$ exist and are finite so that we can utilize Lemma \ref{lm2.8} to evaluate the terms in \eqref{65}. By using \eqref{40} together with \eqref{66}, the distributional expression \eqref{65} becomes 
\begin{align}\label{67}
   &-\partial_x\left(y^{[1]}\right)+q(x)y-\left(\left[y^{[1]}(x_0)\right]-\gamma\{y(x_0)\}+\mu\left\{y^{[1]}(x_0)\right\}+\eta\left\{y'(x_0)\right\}\right)\delta_{x_0}\nonumber\\
   &-\left(\mathcal{A}(p,y)-\eta\{y(x_0)\}\right)\delta'_{x_0}-\left(\left\{y^{[1]}(x_0)\right\}-\frac{\gamma}{4}[y(x_0)]+\frac{\eta}{4}\left[y'(x_0)\right]+\frac{\mu}{4}\left[y^{[1]}(x_0)\right]\right)\beta_{x_0}
   \nonumber\\
   &-\left(\mathcal{B}(p,y)-\frac{\eta}{4}[y(x_0)]\right)\beta'_{x_0}+\mu\left\{y(x_0)\right\}\delta_{x_0}^{[1]}+\frac{\mu}{4}[y(x_0)]\beta_{x_0}^{[1]}=rf.
\end{align}

The next step consists in restricting the action of \eqref{67} to functions in $C_{0}^{\infty}(\R)$. Notice that, for $\varphi\in C_{0}^{\infty}(\R)$, under the assumption that $p_{\pm}(x_0)>0$ exist and are finite we have
\begin{align}
    \delta_{x_0}^{[1]}(\varphi)
&= \{p(x_0)\}\delta'_{x_0}(\varphi)
+\frac{1}{4}[p(x_0)]\beta'_{x_0}(\varphi)=\{p(x_0)\}\delta'_{x_0}(\varphi),\nonumber\\
\beta_{x_0}^{[1]}(\varphi)
&= [p(x_0)]\delta'_{x_0}(\varphi)
+\{p(x_0)\}\beta'_{x_0}(\varphi)=[p(x_0)]\delta'_{x_0}(\varphi),
\end{align}
and, therefore, when acting on $C_{0}^{\infty}(\R)$, \eqref{67} reduces to
\begin{align}\label{68}
   &-\partial_x\left(y^{[1]}\right)+q(x)y-\left(\left[y^{[1]}(x_0)\right]-\gamma\{y(x_0)\}+\mu\left\{y^{[1]}(x_0)\right\}+\eta\left\{y'(x_0)\right\}\right)\delta_{x_0}\nonumber\\
   &-\left(\mathcal{A}(p,y)-\mu\mathcal{B}(p,y)-\eta\{y(x_0)\}\right)\delta'_{x_0}=rf.
\end{align}
The last expression becomes an identity in $\tilde{K}'$ for those $y\in\mathcal{D}_{max}$ satisfying the matching conditions
\begin{align}\label{69}
\left[y^{[1]}(x_0)\right]-\gamma\{y(x_0)\}+\mu\left\{y^{[1]}(x_0)\right\}+\eta\left\{y'(x_0)\right\}&=0,\nonumber\\
    [(py)(x_0)]-\mu\{(py)(x_0)\}-\eta\{y(x_0)\}&=0,
\end{align}
where we have used the expressions for $\mathcal{A}(p,y)$ and $\mathcal{B}(p,y)$ in \eqref{31}.
When the point interactions are absent, namely for $\gamma=\eta=\mu=0$, the matching conditions must reduce to those that ensure the continuity of $y(x)$ and $y^{[1]}(x)$ at $x_0$. This occurs provided that $p_{+}(x_0)=p_{-}(x_0)=\mathfrak{p}>0$. Under this assumption on the function $p(x)$, the matching conditions \eqref{69} become 
\begin{align}\label{69a}
  \left[y^{[1]}(x_0)\right]-\gamma\{y(x_0)\}+\left(\mu+\frac{\eta}{\mathfrak{p}}\right)\{y^{[1]}(x_0)\}&=0,\nonumber\\
 [y(x_0)]-\left(\mu+\frac{\eta}{\mathfrak{p}}\right)\{y(x_0)\}&=0.
\end{align}
It is clear from \eqref{69a} that the matching conditions obtained from the introduction of $\delta^{[1]}_{x_0}$ coincide with those defining the domain $\mathcal{D}_{\gamma,\nu}$ of $\tau_{\gamma,\nu}$ in \eqref{eq:Dgammaeta}  with $\nu=\mathfrak{p}\mu+\eta$. Therefore, Theorem \ref{th2.11} allows us to give the following characterization of the $\delta^{[1]}_{x_0}$ potential
\begin{definition} [Sturm--Liouville $\delta^{[1]}$-interaction]\label{def3.4}
   Let $p_{+}(x_0)=p_{-}(x_0)=\mathfrak{p}>0$ and $\mu\in\mathbb{R}\backslash\{\pm2\}$. The Sturm--Liouville operator corresponding to the differential expression \eqref{2} perturbed by a $\delta^{[1]}$-interaction at $x_0$ of strength $\mu$ is the restriction $T_{0,\mathfrak{p}\mu}$ of $T^{a,b}_{\max}$ given by
      \begin{align}
&T_{0,\mathfrak{p}\mu}y=\rho y, \nonumber\\[1mm]
&y\in\mathcal{D}_{0,\mathfrak{p}\mu}
=
\left\{
y\in\mathcal{D}^{a,b}_{\max}\;\middle|\;
\begin{pmatrix}
y_+(x_0)\\
y^{[1]}_+(x_0)
\end{pmatrix}
=
\begin{pmatrix}
\frac{2+\mu}{2-\mu} & 0\\0 & \frac{2-\mu}{2+\mu}
\end{pmatrix}
\begin{pmatrix}
y_-(x_0)\\
y^{[1]}_-(x_0)
\end{pmatrix}
\right\}.
\end{align}
When $\mu=\pm 2$, the $\delta^{[1]}_{x_0}$-interaction is the self-adjoint restriction $T_{0,\pm 2\mathfrak{p}}$ of $T^{a,b}_{\max}$ given by 
 \begin{align}
&T_{0,\pm 2\mathfrak{p}}y=\rho y, \nonumber\\[1mm]
&y\in\mathcal{D}_{0,\pm2\mathfrak{p}}
=
\left\{
y\in\mathcal{D}^{a,b}_{\max}\;\middle|\;
\begin{aligned}
&y_-(x_0)=0,\quad
y_+^{[1]}(x_0)=0,
&&\text{for }\mu=2,\\
&y_+(x_0)=0,\quad
y_-^{[1]}(x_0)=0,
&&\text{for }\mu=-2
\end{aligned}
\right\}.
\end{align}
\end{definition}
\begin{remark}
    The $\delta^{[1]}_{x_0}$-interaction defined in \eqref{59} with strength $\mu$ is equivalent to a $\delta'_{x_0}$-interaction with strength $\mathfrak{p}\mu$. This occurs since, according to Lemma \ref{lm2.8}, the explicit evaluation of the terms $-D_{x}(p(x)D_xy)$ and $\delta'_{x_0}y$ require that $p_{\pm}(x_0)$ exist and are finite. This restriction implies that \eqref{67} is well defined in the subset of $\tilde{K}$ for which $\varphi_{\pm}'(x_0)$ exist and are finite. On this subset we have
    \begin{align}
     \delta_{x_0}^{[1]}
&= \{p(x_0)\}\delta'_{x_0}
+\frac{1}{4}[p(x_0)]\beta'_{x_0},  
    \end{align}
which shows that $\delta^{[1]}_{x_0}$ can be expressed in terms of already established distributions. To investigate whether $\delta^{[1]}_{x_0}$ can define a novel and independent point potential, one would need to extend the distributional calculus utilized in Section \ref{Sec2} to the case in which the one-sided limits $p_\pm(x_0)$ need not exist. 
\end{remark}

It is possible to obtain further matching conditions at the point $x_0$ that do not necessarily correspond to point interactions. In fact, let us consider, once again, the expression \eqref{41}. By restricting the action of \eqref{41} to the following set of test functions
\begin{align}
    K_{\beta}=\{\varphi\in K\;|\; \{\varphi(x_0)\}=0,\; \{\varphi'(x_0)\}=0\},
\end{align}
we have $\delta_{x_0}(\varphi)=\delta'_{x_0}(\varphi)=0$ and the relation in \eqref{41} reduces to
\begin{align}\label{78}
   -\partial_x\left(y^{[1]}\right)+q(x)y
   -\left(\left\{y^{[1]}(x_0)\right\}-\frac{\gamma}{4}[y(x_0)]+\frac{\eta}{4}[y'(x_0)]\right)\beta_{x_0}-\left(\mathcal{B}(p,y)-\frac{\eta}{4}[y(x_0)]\right)\beta'_{x_0}=rf.
\end{align}
This becomes an identity in $K_{\beta}'$ for those $y\in\mathcal{D}_{max}$ that satisfy the following matching conditions
\begin{align}\label{79}
    \left\{y^{[1]}(x_0)\right\}-\frac{\gamma}{4}[y(x_0)]+\frac{\eta}{4}\left[\left(\frac{y^{[1]}}{p}\right)(x_0)\right]&=0\nonumber\\
    \{(py)(x_0)\}-\frac{\eta}{4}[y(x_0)]&=0,
\end{align}
where we have used the explicit expression for $\mathcal{B}(p,y)$ given in \eqref{31} and the fact that $y'(x)=y^{[1]}(x)/p(x)$ since, by assumption, $p_{\pm}(x_0)>0$ exist and are finite. If we require the zero-interaction limit to hold, the matching conditions \eqref{79} reduce to $\{(py)(x_0)\}=0$ and $\left\{y^{[1]}(x_0)\right\}=0$. These conditions do not ensure the continuity of $y$ and $y^{[1]}$ at $x_0$ required to recover the unperturbed Sturm--Liouville operator. 

If we abandon the zero-interaction limit requirement, the $\beta$-type matching conditions do not represent a point potential in the sense used in this work, but instead describe an interior boundary that persists even at zero coupling. Since $p_{\pm}(x_0)>0$ exist and are finite, it is possible to express \eqref{79} in matrix form as follows
\begin{align}\label{82}
    \begin{pmatrix}
y_+(x_0) \\ y^{[1]}_+(x_0)
\end{pmatrix}
=\begin{pmatrix}
-\frac{2p_{-}(x_0)+\eta}{2p_{+}(x_0)-\eta} & 0\\ -\frac{4\gamma p_{+}(x_0)\{p(x_0)\}}{4p^2_{+}(x_0)-\eta^2} & -\frac{p_{+}(x_0)(2p_{-}(x_0)-\eta)}{p_{-}(x_0)(2p_{+}(x_0)+\eta)}
\end{pmatrix}\begin{pmatrix}
y_-(x_0) \\ y^{[1]}_-(x_0)
\end{pmatrix},\quad 2p_{+}(x_0)\neq\pm\eta,\quad \gamma,\eta\in\mathbb{R}.
\end{align}
When $2p_{+}(x_0)=\eta$, the matching conditions become
\begin{align}\label{83}
    y_{-}(x_0)=0,\quad 4y_{+}^{[1]}(x_0)-\frac{2[p(x_0)]}{p_{-}(x_0)}y_{-}^{[1]}(x_0)=\gamma y_{+}(x_0),
\end{align}
while for $2p_{+}(x_0)=-\eta$ they reduce to
\begin{align}\label{84}
    y_{+}(x_0)=\frac{[p(x_0)]}{2p_{+}(x_0)}y_{-}(x_0),\quad 4y_{-}^{[1]}(x_0)+\gamma\frac{p_{-}(x_0)}{p_{+}(x_0)}y_{-}(x_0)=0.
\end{align}

For the matrix in \eqref{82}, one can compute the determinant to get
\begin{align}\label{85}
    \textrm{det}\begin{pmatrix}
-\frac{2p_{-}(x_0)+\eta}{2p_{+}(x_0)-\eta} & 0\\ -\frac{4\gamma p_{+}(x_0)\{p(x_0)\}}{4p^2_{+}(x_0)-\eta^2} & -\frac{p_{+}(x_0)(2p_{-}(x_0)-\eta)}{p_{-}(x_0)(2p_{+}(x_0)+\eta)}
\end{pmatrix}=\frac{p_{+}(x_0)\left(4p^{2}_{-}(x_0)-\eta^2\right)}{p_{-}(x_0)\left(4p^{2}_{+}(x_0)-\eta^2\right)},
\end{align}
which is, in general, different from unity and, hence, the conditions \eqref{82} (and also the exceptional ones in \eqref{83} and \eqref{84}) do not define self-adjoint restrictions of $T^{a,b}_{max}$. 

It is not difficult to show, by using the determinant \eqref{85}, that when $p_{+}(x_0)=p_{-}(x_0)=\mathfrak{p}>0$, then the matrix in \eqref{82} belongs to $SL(2,\R)$ and the conditions \eqref{82}-\eqref{84} define self-adjoint restrictions of $T^{a,b}_{max}$. So, in this case we can introduce the 
\begin{definition}[Sturm--Liouville $\beta$-type matching conditions]
Let $p_{+}(x_0)=p_{-}(x_0)=\mathfrak{p}>0$ and $2\mathfrak{p}\neq\pm\eta$ with $\eta\in\R$. Then the Sturm--Liouville operator corresponding to the differential expression \eqref{2} endowed with $\beta$-type matching conditions at $x_0$ is the self-adjoint restriction $T_{\beta;\gamma,\eta}$ of $T^{a,b}_{max}$ given by
 \begin{align}\label{86}
&T_{\beta;\gamma,\eta}y=\rho y, \nonumber\\[1mm]
&y\in\mathcal{D}_{\beta;\gamma,\eta}
=
\left\{
y\in\mathcal{D}^{a,b}_{\max}\;\middle|\;
\begin{pmatrix}
y_+(x_0)\\
y^{[1]}_+(x_0)
\end{pmatrix}
=
e^{i\pi}\begin{pmatrix}
\frac{2\mathfrak{p}+\eta}{2\mathfrak{p}-\eta} & 0\\ \frac{4\mathfrak{p}^2\gamma}{4\mathfrak{p}^2-\eta^2} & \frac{2\mathfrak{p}-\eta}{2\mathfrak{p}+\eta}
\end{pmatrix}
\begin{pmatrix}
y_-(x_0)\\
y^{[1]}_-(x_0)
\end{pmatrix}
\right\}.
\end{align}
When $2\mathfrak{p}=\pm\eta$, the $\beta$-type matching condition is the self-adjoint restriction $T_{\beta;\gamma,\pm 2\mathfrak{p}}$ of $T^{a,b}_{\max}$ that coincides with $T_{\gamma,\pm 2\mathfrak{p}}$ given in \eqref{48}. 
\end{definition}

\begin{remark}
    Note that in the zero-interaction limit, the $\beta$-type matching conditions \eqref{86} reduce to $y_{+}(x_0)=-y_{-}(x_0)$ and $y^{[1]}_{+}(x_0)=-y^{[1]}_{-}(x_0)$. This shows, as mentioned earlier, that in this case the interior boundary persists even when $\eta=\gamma=0$. In addition, it is interesting to observe that when $p_{+}(x_0)=p_{-}(x_0)=\mathfrak{p}>0$, the matching matrix associated with the $\beta$-type matching conditions differs from that of the corresponding $\gamma\delta_{x_0}+\eta\delta_{x_0}'$ interaction by an overall factor of $-1=e^{i\pi}$. In this sense, these conditions may be viewed as a $\pi$-twisted version of the $\gamma\delta_{x_0}+\eta\delta_{x_0}'$ interaction.  
    In the Schr\"odinger setting, the overall phase factor in the matching conditions has a physical interpretation. In fact, this phase factor is related to a singular gauge field concentrated at $x_0$ \cite{AFK04,kurasov1996distribution}.  
    This interpretation in terms of singular gauge fields cannot be directly used in the Sturm--Liouville setting since the coefficients $p(x)$ and $r(x)$ change the structure of the differential expression, and a phase transformation can interact non-trivially with them.
\end{remark}

\begin{remark}

One can explore other types of interactions by restricting the action of the expression \eqref{41} to appropriately chosen spaces of test functions.  
To investigate this possibility, we first consider the space on which both $\delta_{x_0}$ and $\beta'_{x_0}$ vanish, namely
\begin{align}
    K_{\delta,\beta'}:=\{\varphi \in K \; | \; \{\varphi(x_0)\} =0, [\varphi'(x_0)]=0\}.
\end{align}
When acting on $K_{\delta,\beta'}$, \eqref{41} reduces to 
\begin{align}
   -\partial_x\left(y^{[1]}\right)+q(x)y+\left(-\mathcal{A}(p,y)+\eta\{y(x_0)\}\right)\delta'_{x_0} 
   +\left(-\left\{y^{[1]}(x_0)\right\}+\frac{\gamma}{4}[y(x_0)]-\frac{\eta}{4}[y'(x_0)]\right)\beta_{x_0}=rf.
\end{align}
which becomes an identity in $K'_{\delta,\beta'}$ for those $y\in\mathcal{D}_{max}$ that satisfy the matching conditions
\begin{align}
    -[(py)(x_0)]+\eta \{y(x_0)\}&=0 \\ -\left\{y^{[1]}(x_0)\right\}+\frac{\gamma}{4}[y(x_0)]-\frac{\eta}{4}\left[\left(\frac{y^{[1]}}{p}\right)(x_0)\right]&=0.
\end{align}
For the zero-interaction limit to hold, one would require $[(py)(x_0)]=0$ and $\{y^{[1]}(x_0)\}=0$, or equivalently $p_+(x_0)y_+(x_0) = p_-(x_0)y_-(x_0)$ and $p_+(x_0)y'_+(x_0)=-p_-(x_0)y_-'(x_0)$. These conditions do not recover the continuity of $y(x)$ and $y^{[1]}(x)$ at $x_0$ required in the zero-interaction limit. 

If we abandon the continuity requirement, the matching conditions can be written as
\begin{align}
    \begin{pmatrix}
        y_+(x_0) \\ y_+^{[1]}(x_0)
    \end{pmatrix} = \begin{pmatrix}
        \frac{2p_-(x_0)+\eta}{2p_+(x_0)-\eta}&&0 \\ \frac{2\gamma p_+(x_0)(\eta-[p(x_0)]}{4p_+^2(x_0)-\eta^2} && \frac{p_+(x_0)}{p_-(x_0)}\frac{(\eta-2p_-(x_0))}{(2p_+(x_0)+\eta)}
    \end{pmatrix}\begin{pmatrix}
        y_-(x_0) \\ y_-^{[1]}(x_0)
    \end{pmatrix}, \quad 2p_+(x_0)\neq \pm \eta, \quad \gamma,\eta \in \R.
\end{align}
In the exceptional cases $2p_+(x_0) = \pm\eta$, the matching conditions become
\begin{align}
\begin{cases}
    y_-(x_0)=0,\\
    4y^{[1]}_+(x_0)-\dfrac{2[p(x_0)]}{p_{-}(x_0)}y_{-}^{[1]}(x_0)=\gamma y_+(x_0),
\end{cases}
\quad \textrm{and},
\quad
\begin{cases}
    y_+(x_0)=-\frac{[p(x_0)]}{2p_{+}(x_0)}y_{-}(x_0),\\
    y^{[1]}_-(x_0)+\dfrac{\gamma p_{-}(x_0)(3p_{+}(x_0)-p_{-}(x_0))}{4p_{+}(x_0)(p_{+}(x_0)+p_{-}(x_0))}y_-(x_0)=0,
\end{cases}
\end{align}
respectively. 

Finally, since
\begin{align}
    \det \begin{pmatrix}
        \frac{2p_-(x_0)+\eta}{2p_+(x_0)-\eta}&&0 \\ \frac{2\gamma p_+(x_0)(\eta-[p(x_0)]}{4p_+^2(x_0)-\eta^2} && \frac{p_+(x_0)}{p_-(x_0)}\frac{(\eta-2p_-(x_0))}{(2p_+(x_0)+\eta)}
    \end{pmatrix} = -\frac{p_+(x_0)}{p_-(x_0)}\frac{(4p_-^2(x_0)-\eta^2)}{(4p_+^2(x_0)-\eta^2)}
\end{align}
the matrix is, as for the $\beta$-type matching condition, does not have determinant $1$ in general. However, when $p_+(x_0)=p_-(x_0) = \mathfrak{p}>0$, the matrix has determinant $-1$.

Another interaction could be introduced by 
restricting \eqref{41} to the set
\begin{align}
    K_{\delta',\beta}:=\{\varphi \in K \; | \; \{\varphi'(x_0)\} =0, [\varphi(x_0)]=0\},
\end{align}
so that $\delta'_{x_0}(\varphi) =\beta_{x_0}(\varphi) = 0$. This case can be treated analogously. Once again, the correct zero-interaction limit cannot be recovered, and, for $p_+(x_0)=p_-(x_0)=\mathfrak p>0$ and $\eta\neq\pm2\mathfrak p$, the resulting matching matrix has determinant $-1$ and hence does not give rise to a self-adjoint restriction of $T_{\max}^{a,b}$.

\end{remark}

\section{An integral derivation of the matching conditions}\label{sec4}

We would like to devote this section to the analysis of the $\delta$ and $\delta'$ perturbations of the Sturm--Liouville differential expression by utilizing localized integration methods more familiar especially in the physics literature. The goal is to offer a rigorous treatment of this approach which has been often used only formally in the literature. For instance, in \cite{G93}, the author derives the matching conditions for a $\delta$ and $\delta^{(n)}$ potentials by integrating the Schr\"odinger equation in a neighborhood of $x=0$.  Unfortunately, in deriving these conditions, integration by parts was used without taking into account the fact that the functions and their derivatives might be discontinuous at $x=0$. For this reason, the calculations missed the singular terms generated by those discontinuities. This issue was raised, for instance in \cite{CoutinhoNogamiPerez1997} (see also \cite{CoutinhoNogamiTomioToyama2005}) and later recognized by the author of \cite{G93} as well in \cite{GriffithsWalborn1999}. The development of the theory of distributions for discontinuous test functions in \cite{kurasov1996distribution} then provided a rigorous framework in which point potentials like $\delta$ and $\delta'$ can be safely analyzed. We utilized that formalism earlier in our treatment of the point potentials in the Sturm--Liouville setting. 

Since integration methods have been used so widely in the literature, we revisit this approach and provide a careful derivation of the appropriate matching conditions for the $\delta_{x_0}$ and $\delta_{x_0}'$ potentials.  

As mentioned above, the main difficulty in the integral approach appears when integrating by parts. Since the derivative is usually interpreted as an ordinary one, integration by parts misses the contributions coming from the possible discontinuity of the integrand. To address this problem, one has to replace ordinary derivatives by distributional derivatives. After this replacement, one can then integrate over a neighborhood of the point $x_0$. 

In order to give a rigorous meaning to the integral of distributions over the finite interval $I_{\varepsilon}$, we introduce suitable smooth cutoff functions (see \cite{HormanderI}).
Let $I_{\varepsilon}=(x_0-\varepsilon,x_0+\varepsilon)$, we define 
\begin{align}\label{cutoff}
    \chi_{\varepsilon}(x)=\chi\left(\frac{x-x_0}{\varepsilon}\right),\quad \textrm{supp}(\chi_{\varepsilon})\subset I_{\varepsilon},\nonumber\\
    \Psi_{\varepsilon}(x)=(x-x_0)\chi_{\varepsilon}(x), \quad \textrm{supp}(\Psi_{\varepsilon})\subset I_{\varepsilon}.
\end{align}
where
\begin{align}
    \chi\in C_{0}^{\infty}(\R), \quad \chi(x)=1,\quad |x|\leq 1/2,\quad \textrm{supp}(\chi)\subset (-1,1).
\end{align}
Note that the definitions in \eqref{cutoff} imply
\begin{align}
\chi_\varepsilon(x_0)=1,\qquad
\chi_\varepsilon'(x_0)=0,\quad  \quad 
\Psi_\varepsilon(x_0)=0,\qquad
\Psi_\varepsilon'(x_0)=1.
\end{align}
With these definitions in mind we have the 
\begin{definition}\label{intdist}
    Let $T\in K'$. The integral of $T$ over $I_{\varepsilon}$ is defined by
    \begin{align}\label{locint}
        \int_{I_{\varepsilon}}T\,dx=\int_{\R}T\chi_{\varepsilon}(x)\,dx:=T(\chi_{\varepsilon}),
    \end{align}
    and the integral of the first moment of $T$ over $I_{\varepsilon}$ is defined by
    \begin{align}\label{momlocint}
       \int_{I_{\varepsilon}}(x-x_0)T\,dx=\int_{\R}T\Psi_{\varepsilon}(x)\,dx:=T(\Psi_{\varepsilon}).
    \end{align}
\end{definition}
\begin{remark}
   Note that the integrals in this definition depend on the cutoff functions $\chi_{\varepsilon}$ and $\Psi_\varepsilon$. However, for a distribution supported at $x_0$, its action on a smooth cutoff function that equals $1$ in a neighborhood of $x_0$ is independent of the particular choice of cutoff function \cite{HormanderI}.
   If $T$ is represented by a function $T(x)\in L_{loc}(\R,dx)$ then the integrals on the right-hand-side of \eqref{locint} and \eqref{momlocint} are ordinary Lebesgue integrals. If $T$ is not represented by a locally integrable function, then the integrals of the right-hand-side of \eqref{locint} and \eqref{momlocint} need to be interpreted as the action of $T$ on $\chi_{\varepsilon}$ and $\Psi_\varepsilon$, respectively.  
\end{remark}

Unlike our previous analysis, where test functions were allowed to be discontinuous at $x_0$, throughout the rest of this section, distributions are assumed to be continuous linear functionals on the space of ordinary test functions, that is, $\varphi\in C_{0}^{\infty}(\R)$.

Let the one-sided limits $f_{\pm}(x_0)$ and $f'_{\pm}(x_0)$ exist and be finite, then the products
$\delta_{x_0}f$ and $\delta'_{x_0}f$ are understood through the multiplication rule \eqref{13} and the definitions \eqref{9} and \eqref{10}, respectively. By using \eqref{locint}, we have
\begin{align}\label{a}
    \int_{I_{\varepsilon}}\delta_{x_0}f(x)dx=\int_{\R}\delta_{x_0}f(x)\chi_{\varepsilon}(x)dx=\{f(x_0)\}\chi_{\varepsilon}(x_0)=\{f(x_0)\},
\end{align}
and 
\begin{align}\label{b}
   \int_{I_{\varepsilon}}\delta'_{x_0}f(x)dx&=\int_{\R}\delta'_{x_0}f(x)\chi_{\varepsilon}(x)dx=-\{(f\chi_{\varepsilon})'(x_0)\}\nonumber\\&=-\{f'(x_0)\}\chi_{\varepsilon}(x_0)-\{f(x_0)\}\chi'_{\varepsilon}(x_0)=-\{f'(x_0)\}.
\end{align}
Similarly, one can compute the first moment of the products $\delta_{x_0}f$ and $\delta'_{x_0}f$ over the finite interval $I_{\varepsilon}$ using \eqref{momlocint} as follows
\begin{align}\label{c}
    \int_{I_{\varepsilon}}(x-x_0)\delta_{x_0}f(x)dx=\int_{\R}\delta_{x_0}f(x)\Psi_{\varepsilon}(x)dx=\{f(x_0)\}\Psi_{\varepsilon}(x_0)=0,
\end{align}
and
\begin{align}\label{d}
   \int_{I_{\varepsilon}}(x-x_0)\delta'_{x_0}f(x)dx&=\int_{\R}\delta'_{x_0}f(x)\Psi_{\varepsilon}(x)dx=-\{(f\Psi_{\varepsilon})'(x_0)\}\nonumber\\&=-\{f'(x_0)\}\Psi_{\varepsilon}(x_0)-\{f(x_0)\}\Psi'_{\varepsilon}(x_0)=-\{f(x_0)\}. 
\end{align}
We are now in a position to compute the integral of the equation \eqref{25} over $I_{\varepsilon}$. Let $y\in\mathcal{D}_{max}$, then
\begin{equation}\label{186}
-\int_{I_{\varepsilon}} D_{x}(pD_xy(x))\,dx+\int_{I_{\varepsilon}} q(x)y(x)\,dx+ \gamma \int_{I_{\varepsilon}}\delta_{x_0}y(x)\, dx+\eta \int_{I_{\varepsilon}}\delta'_{x_0}y(x)\, dx=\int_{I_{\varepsilon}} f(x)r(x)dx.
\end{equation}
Since $q(x)y(x)\in L_{loc}(I,dx)$ and $r(x)f(x)\in L_{loc}(I,dx)$, their corresponding integrals vanish in the limit $\varepsilon\to 0$. For the integral of $\delta_{x_0}$ we get, by using \eqref{a},
\begin{align}
\gamma \int_{I_{\varepsilon}}\delta_{x_0}y(x)\, dx=\gamma\{y(x_0)\}.
\end{align}
The integral containing $\delta'_{x_0}$ needs more care: in fact for functions $y\in\mathcal{D}_{max}$ the prescription in \eqref{b} is well-defined provided that the one-sided limits $p_{\pm}(x_0)$ exist, are nonzero, and are finite. In this case, $y_{\pm}'(x_0)$ necessarily exist and the integral gives
\begin{align}
   \eta \int_{I_{\varepsilon}}\delta'_{x_0}y(x)\, dx= -\eta\{y'(x_0)\}.
\end{align}

For the first integral, we note that when acting on ordinary test functions one has (cf. \eqref{40})
\begin{align}D_x(pD_xy)=\partial_x\left(y^{[1]}\right)+\left[y^{[1]}(x_0)\right]\delta_{x_0}+[(py)(x_0)]\delta'_{x_0},
\end{align}
hence
\begin{align}
 -\int_{I_{\varepsilon}} D_{x}(pD_xy(x))\,dx&=-\int_{\R}\partial_x\left(y^{[1]}\right)\chi_{\varepsilon}(x)\,dx- \left[y^{[1]}(x_0)\right]\int_{\R}\delta_{x_0}\chi_{\varepsilon}(x)\,dx
 -[(py)(x_0)]\int_{\R}\delta'_{x_0}\chi_{\varepsilon}(x)\,dx\nonumber\\
 &=-\int_{\R}\partial_x\left(y^{[1]}\right)\chi_{\varepsilon}(x)\,dx-\left[y^{[1]}(x_0)\right].
\end{align}
Since $\partial_x(y^{[1]})=(qy-ry)\in L_{loc}(I, dx)$, in the limit $\varepsilon\downarrow 0$ we get
\begin{align}
    -\lim_{\varepsilon\downarrow 0}\int_{I_{\varepsilon}} D_{x}(pD_xy(x))\,dx=-\left[y^{[1]}(x_0)\right]. 
\end{align}
Therefore, in the limit $\varepsilon\downarrow 0$, \eqref{186} gives the first matching condition
\begin{align}
    \left[y^{[1]}(x_0)\right]-\gamma\{y(x_0)\}+\eta\{y'(x_0)\}=0,
\end{align}
provided $p_{\pm}(x_0)$ exist, are nonzero, and are finite. 
These condition recovers, of course, the first of \eqref{43}. 

The second matching condition can be obtained by integrating the first moment of equation \eqref{25}. More explicitly, 
\begin{align}\label{186a}
-\int_{I_{\varepsilon}} (x-x_0)D_{x}(pD_xy(x))\,dx&+\int_{I_{\varepsilon}} (x-x_0)q(x)y(x)\,dx+ \gamma \int_{I_{\varepsilon}}(x-x_0)\delta_{x_0}y(x)\, dx+\eta \int_{I_{\varepsilon}}(x-x_0)\delta'_{x_0}y(x)\, dx\nonumber\\
&=\int_{I_{\varepsilon}}(x-x_0) f(x) r(x)dx.
\end{align}
The integrals containing the functions $q(x)$ and $r(x)$ vanish in the limit $\varepsilon\downarrow 0$ for the reasons already mentioned. For the first integral we obtain
\begin{align}
 -\int_{I_{\varepsilon}} (x-x_0)D_{x}(pD_xy(x))\,dx&=-\int_{\R}\partial_x\left(y^{[1]}\right)\Psi_{\varepsilon}(x)\,dx- \left[y^{[1]}(x_0)\right]\int_{\R}\delta_{x_0}\Psi_{\varepsilon}(x)\,dx\nonumber\\
 &-[(py)(x_0)]\int_{\R}\delta'_{x_0}\Psi_{\varepsilon}(x)\,dx
 =-\int_{I_{\varepsilon}}(x-x_0)\partial_x\left(y^{[1]}\right)\,dx+[(py)(x_0)].
\end{align}
Since $\partial_x(y^{[1]})=(qy-ry)\in L_{loc}(I, dx)$ we have
\begin{align}
\lim_{\varepsilon\downarrow0}\int_{I_{\varepsilon}}(x-x_0)\partial_x\left(y^{[1]}\right)\,dx=0,
\end{align}
and, hence, we can conclude that
\begin{align}
 -\lim_{\varepsilon\downarrow0}\int_{I_{\varepsilon}} (x-x_0)D_{x}(pD_xy(x))\,dx =[(py)(x_0)].
\end{align}
By utilizing \eqref{c} and \eqref{d} we find
\begin{align}
    \gamma \int_{I_{\varepsilon}}(x-x_0)\delta_{x_0}y(x)\, dx+\eta \int_{I_{\varepsilon}}(x-x_0)\delta'_{x_0}y(x)\, dx=-\eta\{y(x_0)\}. 
\end{align}
Therefore, in the limit $\varepsilon\downarrow 0$, \eqref{186a} provides the second matching condition, which coincides with the second equation in \eqref{43}
\begin{align}
   [(py)(x_0)]-\eta\{y(x_0)\}=0. 
\end{align}
We have thus recovered both matching conditions in \eqref{43} by
employing localized integration methods.

\section{Example: The Jacobi differential operator}\label{Sec5}

For this example, following \cite{GLPS23}, we consider self-adjoint realizations in $L^2((-1,1);(1-x)^{\alpha}(1+x)^{\beta}dx)$ of the Jacobi differential expression (the case $\alpha=0=\beta$ corresponds to the Legendre differential expression)
\begin{align}\label{A1}
\begin{split} 
\rho_{\alpha,\beta} = - (1-x)^{-\alpha} (1+x)^{-\beta}(d/dx) \big((1-x)^{\alpha+1}(1+x)^{\beta+1}\big) (d/dx),\quad
\alpha, \beta \in\mathbb{R}, \; x \in (-1,1). 
\end{split} 
\end{align}
We will restrict the analysis to the region $\alpha,\beta>-1$. For $\alpha,\beta\in(-1,0)$, the endpoints $x=\pm1$ are regular. We impose Neumann boundary conditions at each regular endpoint and boundary conditions corresponding to the Friedrichs extension
at each singular endpoint, whenever required. The above sets of boundary conditions are known to produce the Jacobi polynomials as eigenfunctions of \eqref{A1} (see e.g. \cite[Rem. A.1]{GLPS23} and \cite[Sec. 23]{Everitt2005}) with the corresponding spectrum given by ${\cal S}=\{n(n+1+\a+\b)\}_{n\in\mathbb{N}_0}$.

Our goal is to study how the spectrum $\mathcal{S}$ changes when the Jacobi differential expression \eqref{A1} is perturbed by a point interaction supported at $x_0\in(-1,1)$ of the form $\gamma\delta_{x_0}+\eta\delta_{x_0}'$ with $\gamma,\eta\in\R$.

To this end, according to \cite[App. A]{GLPS23}, we introduce the following solutions of $\rho_{\a,\b} y(z,\dott) = z y(z,\dott)$
near $x=\pm1$,
\begin{align}
y_{\a,\b,-1}(z,x) &= \mathstrut_2F_1(a_{\a,\b,\sigma_{\a,\b}(z)},a_{\a,\b,-\sigma_{\a,\b}(z)};1+\b;(1+x)/2),    \notag\\ 
y_{\a,\b,1}(z,x) &= \mathstrut_2F_1(a_{\a,\b,\sigma_{\a,\b}(z)},a_{\a,\b,-\sigma_{\a,\b}(z)};1+\a;(1-x)/2),\quad \alpha,\beta>-1,\ z\in\mathbb{C},\ x\in(-1,1), \label{A.22} 
\end{align}
where $\mathstrut_2F_1(\dott,\dott;\dott;\dott)$ denotes the hypergeometric function and we have used the abbreviations 
\begin{align}\label{109a}
a_{\mu,\nu,\pm\sigma} = [1 + \mu+\nu \pm \sigma]/2,\quad \sigma_{\a,\b}(z) = \big[(1+\a+\b)^2+4z\big]^{1/2}, \quad \mu, \nu, \sigma \in \mathbb{C}.
\end{align}
For $\alpha,\beta\in(-1,0)$, we now need to find the normalized solutions that satisfy $y(\pm1)=1$ and the Neumann boundary conditions $y^{[1]}(\pm1)=0$ in order to construct a corresponding characteristic function  whose zeros coincide precisely with the eigenvalues of the perturbed problem. As each of the given hypergeometric functions has a power series representation with constant term $1$ near the corresponding endpoint, these normalized solutions are simply given by $y_{\a,\b,\pm1}(z,x)$. Furthermore, in the singular settings of $\alpha,\beta\geq0$, the solutions $y_{\a,\b,\pm1}(z,x)$ represent principal solutions near the endpoints $\pm1$, respectively. 

In what follows, we construct the characteristic function associated with perturbations of the problems described above, which we will denote collectively with the superscript $Jac$. In the presence of a point interaction supported at $x_0\in(-1,1)$ of the form $\gamma\delta_{x_0}+\eta\delta_{x_0}'$ with $\gamma,\eta\in\R$, following \cite[Sec. 3.1]{FS26}, the characteristic function under the assumption that $2(1-x_0)^{\alpha+1}(1+x_0)^{\beta+1}\neq\pm\eta$ is given by 
\begin{align}
\begin{split}
F^{Jac}_{\alpha,\beta,\gamma,\eta,x_0}(z)&=-y_{\alpha,\beta,1}(z,x_0)\bigg[\frac{4(1-x_0)^{2\alpha+2}(1+x_0)^{2\beta+2}\gamma}{4(1-x_0)^{2\alpha+2}(1+x_0)^{2\beta+2}-\eta^2} y_{\alpha,\beta,-1}(z,x_0)\\
&\qquad\qquad\qquad\qquad+\frac{2(1-x_0)^{\alpha+1}(1+x_0)^{\beta+1}-\eta}{2(1-x_0)^{\alpha+1}(1+x_0)^{\beta+1}+\eta} y^{[1]}_{\alpha,\beta,-1}(z,x_0)\bigg]\\
&\quad+\frac{2(1-x_0)^{\alpha+1}(1+x_0)^{\beta+1}+\eta}{2(1-x_0)^{\alpha+1}(1+x_0)^{\beta+1}-\eta}y^{[1]}_{\alpha,\beta,1}(z,x_0) y_{\alpha,\beta,-1}(z,x_0).
\end{split}
\end{align}

On the other hand, the exceptional cases $2p_{\alpha,\beta}(x_0)\pm\eta=0$ with $p_{\alpha,\beta}(x_0):=(1-x_0)^{\alpha+1}(1+x_0)^{\beta+1}$ lead to a decoupling of the problem at the regular point $x_0$, resulting in separate problems on $(-1,x_0)$ and $(x_0,1)$. In particular, following \cite{FGKS21,FPS25,FS26}, depending on the classification of the endpoints $x=\pm1$, we can write down the characteristic function for each of the individual one-interval problems. Multiplying these individual characteristic functions then yields the characteristic functions for the perturbed problem in these exceptional cases.

Our goal is to compare the spectrum of the Jacobi operator endowed with the point potential $\gamma\delta_{x_0}+\eta\delta_{x_0}'$ with that of the same operator without it. By choosing $x_0=0$ for simplicity, when $\alpha,\beta\in(-1,\infty)$, $\gamma\in\mathbb{R}$, and $\eta\in\mathbb{R}\backslash\{\pm2\}$, the spectrum of the operator \eqref{A1} endowed with the point potential $\gamma\delta+\eta\delta'$ coincides with the zeros in $z$ of the characteristic function
\begin{align}\label{111}
\begin{split}
F^{Jac}_{\alpha,\beta,\gamma,\eta,0}(z)&=-y_{\alpha,\beta,1}(z,0)\bigg[\frac{4\gamma}{4-\eta^2} y_{\alpha,\beta,-1}(z,0)+\frac{2-\eta}{2+\eta} y^{[1]}_{\alpha,\beta,-1}(z,0)\bigg]+\frac{2+\eta}{2-\eta}y^{[1]}_{\alpha,\beta,1}(z,0) y_{\alpha,\beta,-1}(z,0).
\end{split}
\end{align}
Since studying the zeros of \eqref{111} is still quite complicated, we make the additional simplifying assumption $\alpha=\beta\in(-1,\infty)$. In this case, by noticing that $y_{\alpha,\alpha,1}(z,0)=y_{\alpha,\alpha,-1}(z,0)$ and $y^{[1]}_{\alpha,\alpha,1}(z,0)=y'_{\alpha,\alpha,1}(z,0)=-y'_{\alpha,\alpha,-1}(z,0)=-y^{[1]}_{\alpha,\alpha,-1}(z,0)$ via \eqref{A.22}, \eqref{111} can be further simplified to obtain, upon factoring,
\begin{align}\label{eq:94}
F^{Jac}_{\alpha,\alpha,\gamma,\eta,0}(z)&=\frac{2}{\eta^2-4}y_{\alpha,\alpha,-1}(z,0)\tilde{F}_{\alpha,\alpha,\gamma,\eta,0}(z),
\end{align}
where we have introduced the function 
\begin{align}
\label{eq:108}
\tilde{F}_{\alpha,\alpha,\gamma,\eta,0}(z):=2\gamma y_{\alpha,\alpha,-1}(z,0)+(\eta^2+4)y_{\alpha,\alpha,-1}'(z,0).
\end{align}

To analyze the zeros of \eqref{eq:94}, we can use the following identity \cite[Eq. 15.4.28]{DLMF}
\begin{align}
\mathstrut_2F_1(a,b;(1+a+b)/2;1/2)=\sqrt{\pi}\frac{\Gamma((1+a+b)/2)}{\Gamma((a+1)/2)\Gamma((b+1)/2)},
\end{align}
to see that
\begin{align}
y_{\alpha,\alpha,-1}(z,0)&=\sqrt{\pi}\frac{\Gamma(1+\a)}{\Gamma((a_{\a,\a,\sigma_{\a,\a}(z)}+1)/2)\Gamma((a_{\a,\a,-\sigma_{\a,\a}(z)}+1)/2)},\label{eq:96}\\
y'_{\alpha,\alpha,-1}(z,0)&=2\sqrt{\pi}\frac{\Gamma(1+\a)}{\Gamma(a_{\a,\a,\sigma_{\a,\a}(z)}/2)\Gamma(a_{\a,\a,-\sigma_{\a,\a}(z)}/2)},\qquad \a\in(-1,\infty),\ z\in\mathbb{C}.\label{eq:96a}
\end{align}

The relation \eqref{eq:94} shows that the set of zeros of $F^{Jac}_{\alpha,\alpha,\gamma,\eta,0}(z)$ consists of the union of two subsets: the zeros of the function $y_{\alpha,\alpha,-1}(z,0)$ and the zeros of the function $\tilde{F}_{\alpha,\alpha,\gamma,\eta,0}(z)$.

It follows from \eqref{eq:96} that the zeros of $y_{\alpha,\alpha,-1}(z,0)$ occur precisely at those values of $z$ for which one of the gamma functions in the denominator has a pole. These are obtained from setting $(a_{\a,\a,\pm\sigma_{\a,\a}(z)}+1)/2=-k$ for $k\in\mathbb{N}_0$. Note that this subset of zeros corresponds to the set $\{n(n+1+2\alpha)\}_{n\in 2\mathbb{N}_0+1}$ with $\alpha\in(-1,\infty)$, which coincides with the subset of the spectrum of the unperturbed problem that remains unchanged after the introduction of the point potential $\gamma\delta+\eta\delta'$. This should be expected since, for $\a=\b$, the Jacobi operator is invariant under reflection about $x=0$ and its eigenfunctions have definite parity. Since the odd eigenfunctions vanish at the point of support of the interaction, the corresponding eigenvalues $\{n(n+1+2\alpha)\}_{n\in 2\mathbb{N}_0+1}$ remain unchanged upon the introduction of the point potential. However, when $\eta\neq0$, the corresponding eigenfunctions are generally no longer odd, since the $\delta'$-interaction modifies the matching conditions at $x=0$. 

As a check, in the absence of the point potential, namely $\gamma=\eta=0$, the characteristic function reduces to
\begin{equation}\label{117}
F^{Jac}_{\alpha,\alpha,0,0,0}(z)=-2 y_{\alpha,\alpha,-1}(z,0)y'_{\alpha,\alpha,-1}(z,0)=W(y_{\alpha,\alpha,-1}(z,\dott),y_{\alpha,\alpha,1}(z,\dott))(0).
\end{equation}
The zeros of this function are given by those of $y_{\alpha,\alpha,-1}(z,0)$, which are $\{n(n+1+2\alpha)\}_{n\in 2\mathbb{N}_0+1}$, and those of $y'_{\alpha,\alpha,-1}(z,0)$ which coincide with the poles of the gamma functions in the denominator of \eqref{eq:96a}. These poles are located at $a_{\a,\a,\pm\sigma_{\a,\a}(z)}/2=-k$ for $k\in\mathbb{N}_0$ which gives $\{n(n+1+2\alpha)\}_{n\in 2\mathbb{N}_0}$.
This proves that the set of zeros of \eqref{117} matches exactly the spectrum $\{n(n+1+2\alpha)\}_{n\in\mathbb{N}_0}$ of the unperturbed operator \eqref{A1} with $\alpha=\beta\in(-1,\infty)$  as expected.

We can summarize the above discussion as follows. The introduction of the point potential $\gamma\delta+\eta\delta'$ can only affect the subset  $\{n(n+1+2\alpha)\}_{n\in 2\mathbb{N}_0}$ of the eigenvalues of the unperturbed problem $\{n(n+1+2\alpha)\}_{n\in\mathbb{N}_0}$. The eigenvalues corresponding to odd indices remain unchanged, while those affected by the perturbation are determined by the zeros of the function \eqref{eq:108}. Therefore, this function encodes the spectral modifications induced by the point potential $\gamma\delta+\eta\delta'$.

We wish to highlight an interesting feature of this system. When $\gamma=0$, the point interaction at $x=0$ consists solely of a $\delta'$ potential, and the characteristic function \eqref{eq:94} reduces to
\begin{align}\label{118}
F^{Jac}_{\alpha,\alpha,0,\eta,0}(z)
=2\left(\frac{\eta^2+4}{\eta^2-4}\right)
y_{\alpha,\alpha,-1}(z,0)y'_{\alpha,\alpha,-1}(z,0),
\qquad \eta\neq\pm2.
\end{align}
Comparing this expression with \eqref{117}, we obtain
\begin{align}
F^{Jac}_{\alpha,\alpha,0,\eta,0}(z)
=-\frac{\eta^2+4}{\eta^2-4}
F^{Jac}_{\alpha,\alpha,0,0,0}(z).
\end{align}
Since the multiplicative factor is nonzero and independent of $z$, the zeros of the characteristic function, and hence the eigenvalues, are independent of the coupling constant $\eta$. Consequently, for $\alpha=\beta\in(-1,\infty)$ and $\eta\neq\pm2$, the Jacobi operator in \eqref{A1} perturbed by the point potential $\eta\delta'$ has exactly the same spectrum as the corresponding unperturbed operator. So while the eigenfunctions must account for the $\delta'$-interaction, the spectrum itself does not.

\begin{figure}[H]
    \centering
    \includegraphics[width=0.7\linewidth]{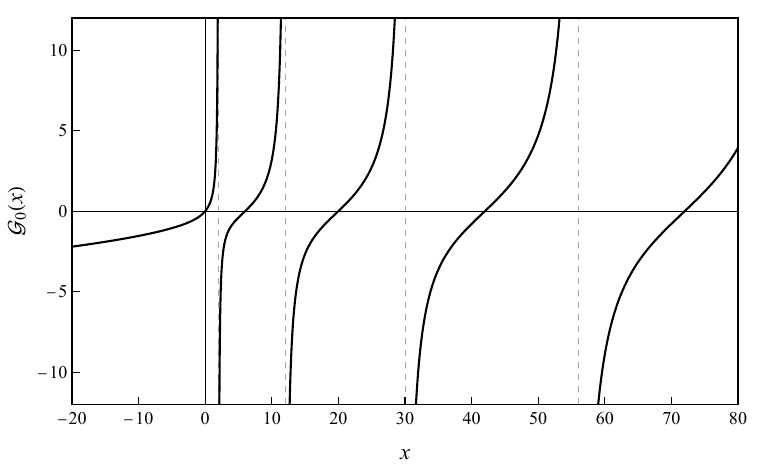}
    \caption{Graph of ${\cal G}_0(x)$. The dashed lines denote the vertical asymptotes.}
    \label{fig:gamma}
\end{figure}

To explicitly study the effect of the point potential $\gamma\delta+\eta\delta'$ on the subset of the unperturbed spectrum affected by the presence of the point potential we consider the following equation for $\alpha\in(-1,\infty)$, $\gamma\in\mathbb{R}\backslash\{0\},$ and $\eta\in\mathbb{R}\backslash\{-2,2\}$:
\begin{align}\label{120}
\frac{\gamma}{\eta^2+4}=-\frac{y'_{\a,\a,-1}(z,0)}{2y_{\a,\a,-1}(z,0)}=-\frac{\Gamma((a_{\a,\a,\sigma_{\a,\a}(z)}+1)/2)\Gamma((a_{\a,\a,-\sigma_{\a,\a}(z)}+1)/2)}{\Gamma(a_{\a,\a,\sigma_{\a,\a}(z)}/2)\Gamma(a_{\a,\a,-\sigma_{\a,\a}(z)}/2)}.
\end{align}
Since we are interested in the behavior of \eqref{120} for real values of $z$, by utilizing \eqref{109a} we can rewrite \eqref{120} for $\Re(z)=x$ more explicitly as
\begin{align}
 \frac{\gamma}{\eta^2+4}=-\frac{\Gamma\left((3+2\a+\sqrt{(1+2\a)^2+4x})/4\right)\Gamma\left((3+2\a-\sqrt{(1+2\a)^2+4x})/4\right)}{\Gamma\left((1+2\a+\sqrt{(1+2\a)^2+4x})/4\right)\Gamma\left((1+2\a-\sqrt{(1+2\a)^2+4x})/4\right)}:={\cal G}_{\a}(x).   
\end{align}
This representation allows us to investigate how the zeros of $\tilde{F}_{\a,\a,\gamma,\eta,0}(z)$ depend on the parameters $\gamma$ and $\eta$. In particular, these zeros can be identified with the intersections of the graph of the function ${\cal G}_{\a}(x)$ with the horizontal line $\gamma/(\eta^2+4)$.
It is not difficult to show from \eqref{120} that the zeros of ${\cal G}_\a(x)$ are $x_{n}=[2n(2n+1+2\a)]_{n\in\N_0}$ which coincide with those of $y'_{\a,\a,-1}(z,0)$. The function ${\cal G}_{\a}(x)$ also has vertical asymptotes at the points $x_{k}=(4k^{2}+2k(3+2\a)+2+2\a)_{k\in\N_0}$ which occur precisely at the zeros of $y_{\a,\a,-1}(z,0)$. A graph of ${\cal G}_0(x)$ is provided in Figure \ref{fig:gamma}. For fixed $\eta\in\R\backslash\{\pm 2\}$, increasing $\gamma$ shifts the intersections of the graph of the function ${\cal G}_\a(x)$ with the horizontal line $\gamma/(\eta^2+4)$ to the right. As $\gamma\to\infty$ the intersections approach the vertical asymptotes from the left. This means that as $\gamma>0$ becomes larger the subset of the spectrum affected by the point potential, namely $\{n(n+1+2\alpha)\}_{n\in 2\mathbb{N}_0}$, moves to the right and approaches, as $\gamma\to\infty$, the set $(4k^{2}+2k(3+2\a)+2+2\a)_{k\in\N_0}$. Similarly, as $\gamma$ becomes increasingly negative, the part of the spectrum given by $\{n(n+1+2\alpha)\}_{n\in 2\mathbb{N}_0}$ shifts to the left and approaches the vertical asymptotes at $(4k^{2}+2k(3+2\a)+2+2\a)_{k\in\N_0}$ from the right. This occurs for all $n\in\N^{+}$ except for $n=0$. From Figure \ref{fig:gamma} one notices that the eigenvalue corresponding to $n=0$ approaches $-\infty$ as $\gamma\to-\infty$. 
This observation can be proved analytically as follows. To study the behavior of ${\cal G}_{\a}(x)$ as $x\to-\infty$ we analyze the large $x>0$ behavior of ${\cal G}_{\a}(-x)$. For any fixed $\alpha\in(-1,\infty)$ whenever $x>(1+2\a)^2/4$ we have 
\begin{align}
 {\cal G}_{\a}(-x)= -\frac{\Gamma\left((3+2\a+i\sqrt{4x-(1+2\a)^2})/4\right)\Gamma\left((3+2\a-i\sqrt{4x-(1+2\a)^2})/4\right)}{\Gamma\left((1+2\a+i\sqrt{4x-(1+2\a)^2})/4\right)\Gamma\left((1+2\a-i\sqrt{4x-(1+2\a)^2})/4\right)}.  
\end{align}
We can use the property $\Gamma(\bar{z})=\overline{\Gamma(z)}$ and rewrite the above equation as
\begin{align}
 {\cal G}_{\a}(-x)=-\left|\frac{\Gamma\left((3+2\a+i\sqrt{4x-(1+2\a)^2})/4\right)}{\Gamma\left((1+2\a+i\sqrt{4x-(1+2\a)^2})/4\right)}\right|^{2}.  
\end{align}
The asymptotic formula \cite[Eq. 5.11.9]{DLMF} for fixed $w$
\begin{align}
    |\Gamma(w+iy)|=\sqrt{2\pi}|y|^{w-1/2}e^{-\pi|y|/2}(1+O(|y^{-2}|)),\quad |y|\to\infty,
\end{align}
allows us to write, for fixed $\a\in(-1,\infty)$ and $x\to\infty$, 
\begin{align}
   {\cal G}_{\a}(-x)\sim-\frac{1}{4}\sqrt{4x-(1+2\a)^2}, 
\end{align}
which shows that as $x\to-\infty$, the function ${\cal G}_{\a}(x)\to-\infty$. This implies that as $\gamma\to-\infty$ the first intersection from the left of the graph of the function ${\cal G}_{\a}(x)$ with the horizontal line $\gamma/(\eta^2+4)$ approaches $-\infty$. Hence, the eigenvalue branch originating from the zero eigenvalue of the unperturbed operator {\it escapes} to $-\infty$ as $\gamma\to-\infty$. 

\begin{figure}[H]
    \centering
 \includegraphics[width=0.5\linewidth]{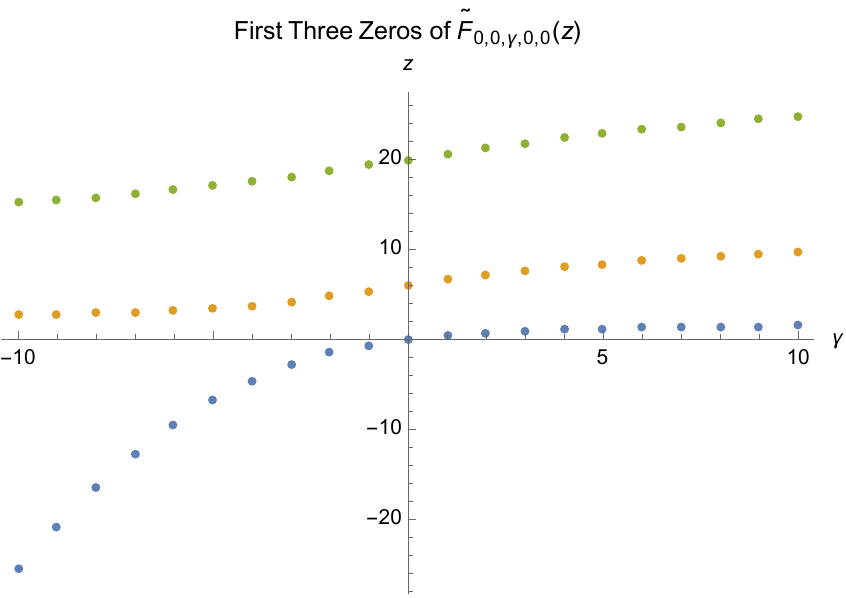}
    \caption{The first three zeros of \eqref{eq:108} for $\alpha = \eta = 0$, varying $\gamma \in \{-10,-9,...,10\}$.}
    \label{fig:1}
\end{figure}

\begin{figure}[H]
    \centering
    \includegraphics[width=0.5\linewidth]{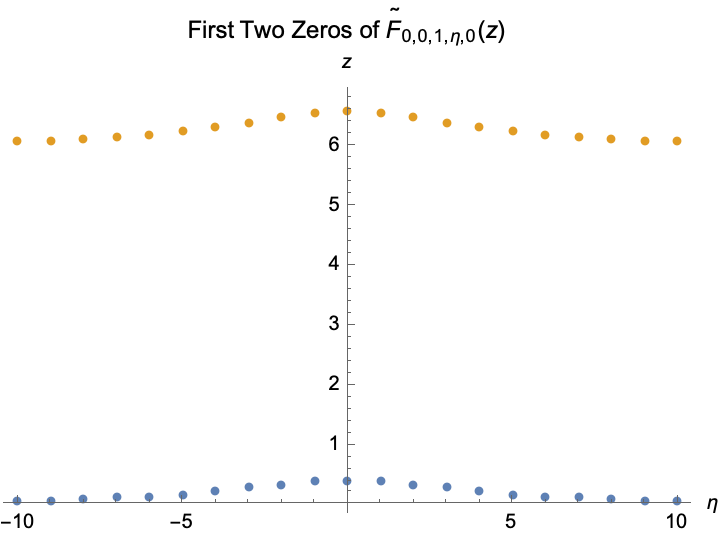}
    \caption{The first two zeros of \eqref{eq:108} for $\alpha = 0$, $\gamma = 1$, varying $\eta \in \{-10,-9,...,10\}$.}
    \label{fig:2}
\end{figure}

In Figures \ref{fig:1} and \ref{fig:2}, we illustrate the dependence of the eigenvalues affected by the point potential on the coupling constants $\gamma$ and $\eta$, respectively. Since the odd-indexed eigenvalues of the unperturbed operator remain unchanged, we plot 
only the zeros of $\tilde{F}_{\alpha,\alpha,\gamma,\eta,0}(z)$ given in \eqref{eq:108}.
In Figure \ref{fig:1}, we plot the first three zeros of \eqref{eq:108} for $\alpha=\eta=0$, corresponding to the Legendre operator perturbed by a pure $\delta$-interaction. For $\gamma=0$, these zeros coincide with the eigenvalues $0$, $6$, and $20$ of the unperturbed operator. In Figure \ref{fig:2}, we illustrate the effect of varying the strength of the $\delta'$-interaction on the first two zeros of \eqref{eq:108} for fixed $\alpha=0$ and $\gamma=1$. Note that, in the exceptional cases $\eta=\pm2$, the zeros of
\eqref{eq:108} also coincide with the eigenvalues of the corresponding Robin half-interval problem.
As is apparent from \eqref{120}, for fixed $\gamma\neq0$, increasing $|\eta|$ reduces the magnitude of the ratio $\gamma/(\eta^2+4)$. Consequently, as $|\eta|\to\infty$, 
the eigenvalues affected by the point potential approach their corresponding unperturbed values.

\end{document}